\documentclass[letterpaper,twocolumn,10pt]{article}
\usepackage{usenix}

\usepackage{tikz}
\usepackage{amsmath}

\usepackage{filecontents}
\usepackage{tcolorbox}
\usepackage{xcolor,soul}
\usepackage{enumitem}
\usepackage{adjustbox}
\usepackage{amsfonts}
\usepackage{xspace}
\usepackage{stfloats}
\usepackage{listings}
\usepackage{diagbox}
\usepackage{cite}
\usepackage{url}
\usepackage{graphicx}
\usepackage{xurl}
\newcommand{\newpar}[1]{\smallskip\noindent\textbf{#1.}\xspace}
\newcommand{\numSession}{880}

\begin{document}

\date{}

\title{\Large \bf Characterizing and Detecting Harassment in Social Virtual Reality}

\author{
{\rm Zihao Su\textsuperscript{1}},
{\rm Kyle Zeng\textsuperscript{2}},
{\rm Dongyu Meng\textsuperscript{3}},
{\rm Yigitcan Kaya\textsuperscript{4}},\\
{\rm Gianluca Stringhini\textsuperscript{5}}
{\rm Christopher Kruegel\textsuperscript{1}}
{\rm Giovanni Vigna\textsuperscript{1}}
\\[1ex]
\textsuperscript{1}University of California, Santa Barbara \quad
\textsuperscript{2}OpenAI \quad \\
\textsuperscript{3}Palo Alto Networks \quad
\textsuperscript{4}Indiana University Bloomington \quad
\textsuperscript{5}Boston University \quad
}

\maketitle

\subsection*{Abstract}
Harassment in social virtual reality (VR) is a new form of online abuse, in which harassers target victims through multi-modal channels including voice, gestures, body motion, and physical proximity.
However, studies of harassment in these environments have been limited by the absence of large-scale, interaction-level datasets.
In this paper, we study the first substantive harassment interaction dataset, which we recorded from a popular social VR application.
Using automated agents deployed in public lobbies of Rec Room, a widely popular social VR platform, we collected multi-modal user activity data from 37,419 unique users across 1,221 hours of gameplay.
To analyze the dataset, we developed an automated labeling protocol that uses large language models (LLMs) to identify instances of harassment.
The LLMs relied on a structured codebook, created through a hybrid human-AI process and refined with both human judgment and LLM reasoning, to perform precise, scalable, and reproducible labeling with high agreement with human annotations.
As a proof of concept, we further explored opportunities for real-time detection with distilled models to serve as filters and reduce AI labeling costs.
Our analysis reveals that harassment was pervasive in this setting, occurring in 86\% of non-idle Rec Room public lobby sessions during our collection window, and that non-verbal events, which are absent on text-based platforms, are necessary to identify a substantial fraction of incidents. The findings inform the design of automated moderation systems for social VR platforms.


\section{Introduction}
\begin{tcolorbox}[colback=white,
                  colframe=black,
                  boxrule=0.4pt,
                  sharp corners,
                  left=4pt,
                  right=4pt,
                  top=2pt,
                  bottom=2pt]
\textbf{\color{red}{Content Warning}:} This paper contains descriptions and excerpts of harassment, including offensive language, profanity, and other potentially distressing content.
\end{tcolorbox}
In recent years, virtual reality (VR) has surged in popularity, reaching an estimated 171 million users worldwide and a \$68 billion market~\cite{vr_stats_2025}, driven in part by the growth of social VR applications that let users interact and socialize in immersive environments~\cite{social_vr_growth}.

Social VR has enabled new forms of online abuse, in which harassers target victims through multi-modal channels that include voice, gestures, body motion, and proximity~\cite{grope_vr,ccdh2021metaverse,vr_harassment_news,blackwell2019harassment,metaverse_dark_side}.
Some cases have even triggered police investigations~\cite{police_investigate}.
Furthermore, recent research estimates that harassment incidents occur roughly every seven minutes~\cite{ccdh2021metaverse}, underscoring the urgency of the problem.
While the broader landscape of online abuse has seen sustained measurement and systems work at top security venues~\cite{thomas2021sok,tseng2020tools,stephenson2023abuse,shen2025hatebench}, prior empirical work on social VR harassment has been largely qualitative: through interviews, surveys, or simulated experiments, studies have explored its characteristics and risks from diverse participant perspectives~\cite{fiani2024exploring,schulenberg2023creepy,freeman2022disturbing,blackwell2019harassment,deldari2023investigation,shriram2017all,fiani2022investigating}, as well as the usage and effectiveness of current safety features~\cite{abhinaya2024enabling,weerasinghe2025beyond}.
These efforts offer {\em qualitative} insights but rely on self-reports or simulated experiments, which lack the breadth and fidelity of ``in-situ'' observations of real-world harassment.
Zheng et al.~\cite{zheng2023understanding} approached this gap by manually coding 212 YouTube videos uploaded by social VR users, an approach that scales poorly and is subject to reporting bias from selective uploads, yielding qualitative insight rather than a structured dataset.
As a result, no dataset currently supports {\em quantitative} analysis of harassment in social VR, because building one is challenging.
Unlike text-based forums such as Reddit, where user interactions are archived, social VR interactions are ephemeral and can only be recorded in real time.
Data collection must also record player activity accurately (e.g., detecting physical contact), comprehensively (e.g., capturing all involved players), and at scale.

\begin{figure*}[t]
  \centering
  \includegraphics[width=0.95\textwidth]{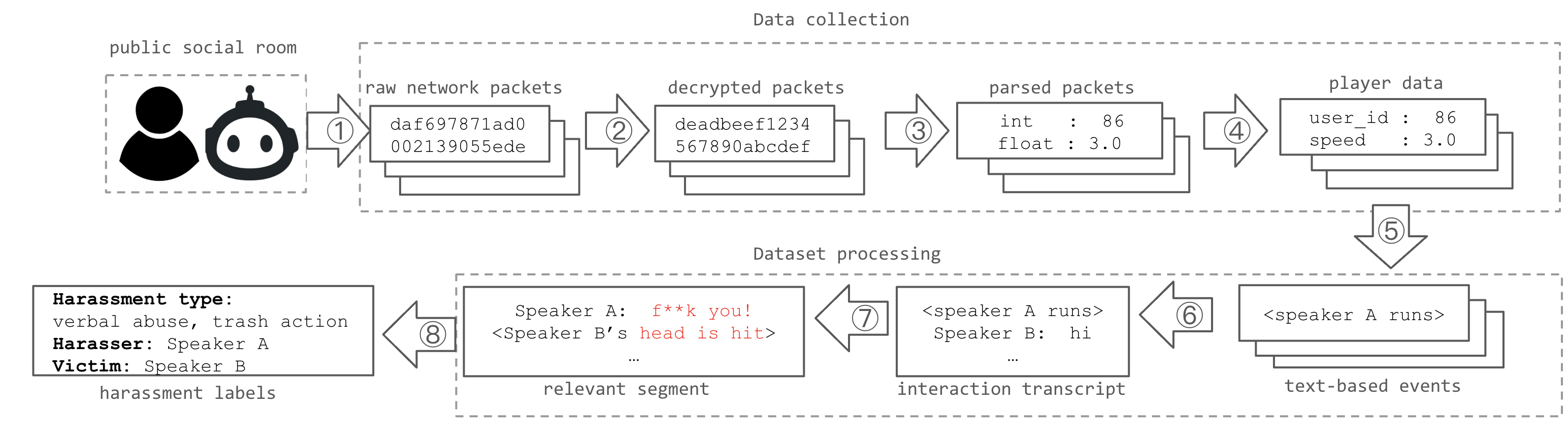}
  \caption{Harassment labeling pipeline. \raisebox{.5pt}{\textcircled{\raisebox{-.9pt} {1}}} When an automated agent joins a public social room, it records the network traffic. \raisebox{.5pt}{\textcircled{\raisebox{-.9pt} {2}}} We then decrypt the raw packets, \raisebox{.5pt}{\textcircled{\raisebox{-.9pt} {3}}} parse them, and \raisebox{.5pt}{\textcircled{\raisebox{-.9pt} {4}}} extract their semantics to get the player data. \raisebox{.5pt}{\textcircled{\raisebox{-.9pt} {5}}} Then, we transform the player data into individual text-based events, \raisebox{.5pt}{\textcircled{\raisebox{-.9pt} {6}}} group them into transcripts of player interactions, and \raisebox{.5pt}{\textcircled{\raisebox{-.9pt} {7}}} filter for relevant segments that potentially contain harassment. \raisebox{.5pt}{\textcircled{\raisebox{-.9pt} {8}}}~These segments are then sent to LLM to retrieve the harassment labels.}
  \label{fig:full_flow}
\end{figure*}

To fill this gap, we created the first large-scale social VR dataset, which captures interactions between players from 1,221 hours of gameplay in Rec Room, one of the most widely used social VR games, with more than 100 million users~\cite{recroom_user}.\footnote{Rec Room ceased operation in June 2026, after our data collection and analysis had concluded. This does not affect the validity of our findings, which are a point-in-time measurement; we discuss the implications in Section~\ref{subsec:limitation}.}
Our data collection (Figure~\ref{fig:full_flow}) was inspired by Su et al.~\cite{remote_keylogging}, who reconstructed other players' hand motions directly from the network traffic of social VR games.
The intuition is that, to render other players in a room, a client receives their data from the game server, so analyzing server-to-client traffic lets us collect that data and reconstruct their interactions.
We deployed 20 automated agents in random public social rooms, recorded the traffic their clients received, and extracted the player data by decrypting and parsing it through reverse engineering.

Next, we transformed the player data into text-based transcripts that capture interactions with {\it both} verbal and non-verbal features.
This interactive, non-verbal data poses novel challenges for harassment detection (Section~\ref{subsec:relatedwork_traditional_detection}).
To detect harassment reliably, we developed an LLM-based method that follows a codebook iteratively refined through human-AI collaboration, incorporating reasoning from both human annotators and AI models.

We then quantitatively characterize harassment by examining harassment types and player roles (harassers vs. victims).
We also examine the unique challenges of detection in social VR: the impact of non-verbal events (e.g., physical contact) and whether existing toxicity detectors can reliably detect harassment in VR.
Lastly, because LLM labeling is expensive, we explore, as a proof of concept, solutions to reduce LLM cost of real-time detection using distilled models that filter out harassment-irrelevant data.

\smallskip 
\noindent In this paper, we make the following contributions:

\begin{itemize}\setlength\itemsep{1pt}
\item We collect the first large-scale dataset of harassment in real-world social VR, capturing multi-modal interactions among 37,419 unique users over 1,221 hours of gameplay in Rec Room public lobbies, collected over five days on a fixed game version.
We release an anonymized version with abstracted event sequences of the harassment interactions, along with our analysis code (Appendix~\ref{subsec:open_science}).
\item We demonstrate the feasibility of characterizing and detecting harassment consistently with LLMs using a codebook developed iteratively through a hybrid human-AI collaboration process.
\item We provide the first quantitative analysis of harassment on a social VR platform, examining harassment types, harasser and victim behaviors, and the role of non-verbal events.
In our dataset, we find that harassment is pervasive, occurring in 86\% of non-idle Rec Room public lobby sessions during our collection window, and that non-verbal events, absent on text-based platforms, are necessary to identify a substantial fraction of incidents.
\item As a proof of concept, we explore opportunities for real-time detection by using distilled models as filters to reduce AI costs.
\end{itemize}

\section{Related Work}
\newpar{Online Abuse Measurements}
\label{subsec:relatedwork_abuse_measurement}
Empirical measurement of online abuse is an established line of work at top-tier security venues.
Thomas et al.~\cite{thomas2021sok} systematized the landscape of hate and harassment online, distinguishing the technical, behavioral, and social facets of adversarial behavior across platforms.
Attacker-side studies have characterized the tools and tactics abusers use in their communities:
Tseng et al.~\cite{tseng2020tools} provided the first measurement of online forums where intimate-partner-surveillance abusers discuss strategies, surfacing a taxonomy of techniques drawn from perpetrators.
Recent work extends this framing to non-traditional surfaces: Stephenson et al.~\cite{stephenson2023abuse} characterized how IoT and smart-home features are repurposed for interpersonal abuse, formalizing the resulting abuse vectors.
Our work follows this trajectory by providing the first measurement of an abuse ecosystem in social VR, where multi-modal interaction (voice, gesture, body motion, proximity) introduces abuse modalities not available on text-based platforms.

\newpar{Traditional Toxicity Detection}
\label{subsec:relatedwork_traditional_detection}
Widely deployed toxicity detectors (e.g., Perspective API~\cite{perspectiveapi} and Amazon Comprehend~\cite{amazonComprehendToxicity}) are typically built for isolated utterances (e.g., a tweet or single comment), scoring each piece of text independently rather than modeling interaction-level context.
This reflects their deployment on text-based platforms, where moderation decisions are made per post.

Prior work helps explain why an utterance-level design is often sufficient in traditional settings. 
Pavlopoulos et al.~\cite{pavlopoulos2020toxicity} find that adding conversational context (e.g., the parent comment) yields no consistent improvement, largely because strongly context-dependent cases are rare in common benchmarks.
Anuchitanukul et al.~\cite{anuchitanukul2022revisiting} similarly show that naïvely adding context (e.g., concatenating history) often provides little benefit; gains emerge only when context is represented to match the conversational structure and the dataset contains sufficiently informative context.
Together, these findings suggest that for many text-based datasets, utterance-level models already capture most of the signal needed for aggregate performance.

This conclusion does not necessarily carry over to interactive settings: in text-only in-game chat, where interpretation depends on chat history, Yang et al.~\cite{yang2023towards} show that incorporating broader history and speaker information can substantially improve detection.
Social VR further amplifies this mismatch, because harassment is inherently interaction-level and multi-modal, with non-verbal features (e.g., gestures) identified by prior work as key components of VR harassment~\cite{zheng2023understanding}.
In this work, we empirically examine the unique challenges of harassment detection in VR by (1) exploring the impact of non-verbal features (Section~\ref{subsec:nonverbal_ablation}) and (2) comparing our context-aware LLM approach with existing toxicity detectors (Section~\ref{subsec:compare_traditional}).


\newpar{Online Game Harassment Datasets}
Researchers have introduced datasets along with corresponding detection methods for identifying toxic behaviors in online games~\cite{blackburn2014stfu,martens2015toxicity,naseem2025gametox,stoop2019detecting}.
Blackburn et al.~\cite{blackburn2014stfu} employed a supervised learning approach to predict toxicity labels gathered from crowdsourced toxicity reports in League of Legends (LoL).
Stoop et al.~\cite{stoop2019detecting} used a similar LoL dataset and proposed a supervised approach to predict per-player toxicity estimates, enabling real-time harassment detection as the conversation develops.
In addition, Martens et al.~\cite{martens2015toxicity} classified toxic remarks from chat logs in Defense of the Ancients (DOTA) through a lexicon-based annotation system.
Naseem et al.~\cite{naseem2025gametox} built a dataset from the chat recordings of World of Tanks (WoT), and used LLMs to create pseudo-labels for toxicity. 
To our knowledge, no similar dataset exists for social VR, which, unlike traditional online games, features rich multi-modal interactions between players.
Without one, it is difficult to design or evaluate effective harassment detection and prevention.

\newpar{Toxicity Labeling with Large Language Models}
With the rise of LLMs, researchers have explored ways to reduce manual effort in labeling toxic content.
Thomas et al.~\cite{thomas2024supporting} showed the feasibility of using LLMs to annotate harmful content with high accuracy through a well-written, optimized prompt.
Wang et al.~\cite{wang2024human} proposed a multi-stage human-AI method that (1) uses LLMs to generate initial labels, (2) applies a separate verifier model to assess them, and (3) passes poorly labeled data to humans for further annotation.
The authors demonstrated high accuracy for hate speech detection using this method.
In this paper, we treat LLMs as human annotators, labeling harassment by prompting the model to follow a codebook developed iteratively through human-AI collaboration until all annotators reached high agreement.

\section{Data Collection}
\label{sec:data_collection}

Unlike text-based forums, where interactions can be collected after the fact, social VR interactions are ephemeral and can only be recorded in real time.
We therefore recorded the player synchronization data in the network traffic from the game server (Appendix~\ref{subsec:network_sync}), capturing the multi-modal data in player interactions: voice, text, gesture, movement, and additional game-specific events.
Unlike video recordings, which capture only what falls within the observer's field of view, network traffic contains the activities of \emph{every} user in the room, making the capture comprehensive (e.g., speech from players across the map, outside the observer's view, is still recorded).
We verified this before collection: an agent standing in a corner facing the wall still recorded everything, regardless of other users' actions or positions.
With this method, 20 automated agents collected 1,221 hours of player activity from public lobbies in Rec Room between October 24--28, 2024.

We designed our data collection with ethics as a priority. 
To assess ethical implications and minimize risks, we submitted our detailed study plan to our IRB and received approval (Appendix~\ref{subsec:ethics}).

Player data collection consists of the following steps (as illustrated in Figure~\ref{fig:full_flow}):

\newpar{Step 1: Automated Data Collector Agents}
We built and deployed automated data collector agents.
We built the agent controller using PyAutoGUI~\cite{PyAutoGUI}, with a feedback loop that reads the agent's location from the on-screen UI and issues inputs to move it to the desired location.
Each agent automatically launches Rec Room, joins a random public lobby instance (there was only one button for the agent to select for the public lobby, and Rec Room randomly assigns the room instance for the agent), and records the inbound network traffic (which contains other players' synchronization data) using Scapy~\cite{scapy}.
To increase data diversity, each agent joins a new random lobby every hour.
To scale up, we deployed 20 agents on Amazon Web Services (AWS).

\newpar{Step 2: Traffic Decryption}
The recorded traffic is encrypted, so it cannot be analyzed directly.
Decryption requires the secret key that the client uses, which the game client stores in memory to decrypt traffic during a session.
For each room an agent stayed in, we extracted this key from memory and decrypted the traffic.

\newpar{Step 3: Packet Parsing}
Decryption yielded the same raw data the game client uses for player synchronization.
To parse this raw data into fields (e.g., integers), we reverse-engineered the game's network parsing module.

\newpar{Step 4: Semantic Reversing}
After parsing packets into fields, we reverse-engineered their semantics to interpret player data (i.e., the meaning of each field), by running controlled in-game experiments over a range of player behaviors and observing how the traffic changed~\cite{remote_keylogging}.

This was challenging because the game was a \emph{moving target}, updated weekly.
Reverse-engineering its binary was time-consuming, introducing a delay between traffic collection (Step~1) and parsing (Step~3), so by the time parsing was possible the game had often advanced several versions, causing mismatches between the latest traffic and the parsing routines.
We therefore captured traffic for a single game version (over five days) and focused on correctly processing that dataset.

Overall, we collected raw player synchronization data covering 59,619 user sessions (from joining a room until leaving) across 1,221 hours of gameplay, involving 37,419 unique users (Appendix~\ref{appendix:player_activities} details general player activities).

\section{Interaction Dataset}
\label{sec:interaction_dataset}

To systematically analyze the collected synchronization data, we converted the multi-modal user data into text-based interaction transcripts, which are sequences of verbal and non-verbal exchanges between players (see Figure~\ref{fig:transcript-violent-example} for an example).

\subsection{Player Data}
We extracted the following interactions data for each player:

(1) \emph{Voice}: Separate voice tracks for each player.
  
(2) \emph{Text message}: Public messages that players broadcast.
  
(3) \emph{Body motion}: The position and orientation of each user's head and two hands at each timestamp (i.e., each player synchronization, which is every 1/15 second).

(4) \emph{Movement}: Player velocity vector at each timestamp. 

(5) \emph{Face expression}: Eyes/mouth shape at each timestamp.

(6) \emph{Clapping event}: Records an event when a player's hands physically collide with each other.

(7) \emph{Player enter/leave event}: Records the time when a player enters and leaves the room.

(8) \emph{Player profile}: Includes users' username, the previous room they have been in, whether they are in the same player party (i.e., friend group) as other players, junior accounts status, and more.

To validate the extracted player data, we built a custom Unity application that replays it (Appendix~\ref{appendix:player_reconstruction_app}) and compared its output against reference gameplay videos we recorded.
The replay faithfully reconstructed Rec Room gameplay except for player positions (Appendix~\ref{appendix:player_location_tracking}); we also used it to visualize gameplay for manual validation.

\subsection{Text Representation Events of Player Data}

\begin{table}[t]
\centering
\caption{Text representation of player event types}
\label{tab:text_representation}
\begin{adjustbox}{max width=\columnwidth}
\begin{tabular}{l l}
\hline
\textbf{Event type} & \textbf{Text representation} \\
\hline
Verbal data & Speaker X: \textless voice/text\textgreater{} \textit{utterance} \\
           & e.g., Speaker A: \textless voice\textgreater{} Don't touch me! \\
\hline
Non-verbal sound & \textless Speaker A makes \textit{non-verbal sound}\textgreater{} \\
                 & e.g., \textless Speaker A makes screaming sound\textgreater{} \\
\hline
Gesture & \textless Speaker X \textit{performs gesture} with left/right hand\textgreater{} \\
        & e.g., \textless Speaker A reaches forward with right hand\textgreater{} \\
\hline
Body contact & \textless Speaker A and Speaker B have body contact\textgreater{} \\
\hline
Head smacking & \textless Speaker A's head is hit\textgreater{} \\
\hline
Movement & \textless Speaker A runs\textgreater{} \\
\hline
Leave event & \textless Speaker A leaves room\textgreater{} \\
\hline
\end{tabular}
\end{adjustbox}
\end{table}

We transform each type of player data into an event with a text representation (Table~\ref{tab:text_representation}), so that all events can later be merged into interaction transcripts in a unified format.

\newpar{Verbal Data}
\label{subsubsec:verbal_data}
Verbal data includes \emph{voice data} and \emph{text message data}.
To transcribe \emph{voice data}, we used OpenAI Whisper's `large' model~\cite{whisper}, a widely used speech-to-text model that outputs text segments (roughly sentences).
To exclude noise (e.g., hallucination), we followed common practice and dropped segments with a no-speech probability over 0.6~\cite{openai_whisper_discussion29,whisper_threshold}. 



\newpar{Non-verbal Sound}
To enrich the verbal context, we extracted non-verbal audio events with YAMNet~\cite{yamnet}, a pre-trained classifier over 521 audio events (e.g., screaming).
It labels each 0.96-second audio chunk, with 0.48-second overlaps.
To reduce redundancy, we merged neighboring labels into clusters and excluded the ``speech'' and ``silence'' classes.

\newpar{Gesture}
From \emph{body motion}, we extracted three types of gestures:\\
(1) \emph{Sustained hand reaching}: a player's hands remain extended (over 43 cm from the head, 90th percentile) for more than three seconds, which may indicate unwanted touching (e.g., reaching toward another player). \\
(2) \emph{Sustained fast hand movement}: a player's hand velocity exceeds 2.4 m/s (90th percentile) for over three seconds, which may accompany embodied harassment (e.g., repeated hitting~\cite{gamer2025streamable}). \\
(3) \emph{Sustained head covering}: a player's hand remains within 20 cm of the head (10th percentile) for more than three seconds, which may occur when reacting to harassment (e.g., instinctively avoiding a hit)~\cite{zheng2023understanding}.

We set the distance and velocity thresholds as percentiles of the motion data in our dataset, and we chose the three-second minimum duration as a heuristic to exclude brief, incidental motion.
Since gesture extraction is rule-based on kinematic thresholds, we sanity-checked it by replaying 20 randomly selected examples per gesture type in our Unity application (Appendix~\ref{appendix:player_reconstruction_app}).
All matched their intended definitions (e.g., every hand-reaching event was a hand-reaching behavior).
Note that we treat gestures as neutral observations given to the labeler as context, not as indicators of harassment on their own.
Still, they are more frequent in harassment (see Section~\ref{subsec:nonverbal_ablation}).



\newpar{Body Contact}
We used the \textit{clapping event} as the body contact event, indicating that two players are in close proximity, which may be relevant to embodied harassment (e.g., unwanted touching).

\newpar{Head Smacking}
Besides player emotes (e.g., happy face), \textit{face expression} data also captures expressions from physical interactions.
We extracted those resulting from head smacking (a player's head is hit by another player's hand), given its relevance to harassment.

\newpar{Movement}
From \textit{movement} data, we extracted sustained running, which may happen when a harasser chases a victim or a victim flees.
We captured windows where a player's velocity exceeded 3.5~m/s (90th percentile) for over three seconds.
As with gestures, we sanity-checked 20 randomly selected movement events; all represented fast movement.

\newpar{Leave Event}
We used \textit{leave event} to record when a player leaves the room, which may be relevant when a player flees the room in response to harassment.

\subsection{Interaction Transcript}
\label{subsec:interaction_transcript}
We then merged the per-type event representations into interaction transcripts, which capture exchanges between players.
Ideally, interactions could be identified by players' physical proximity, but we could not fully reverse-engineer their precise locations.
Although movement data tracks positions accurately under ideal conditions, it grows unreliable over time under complex object collisions (e.g., a player colliding with a wall or others), which are very difficult to simulate (Appendix~\ref{appendix:player_location_tracking}).

Instead, we grouped the event data within each room into coherent interactions using a temporal segmentation heuristic based on event timestamps.
We define an interaction as a contiguous sequence of events in which the gap between adjacent events stays below a threshold (three seconds).
We treat a gap of three seconds or more (a silence in the room) as a natural boundary, where players are no longer actively engaged, and start a new interaction.
To verify that this boundary does not systematically split harassment-related interactions, we sanity-checked 50 randomly selected interactions and their neighbors.
44 were grouped as expected; the other 6 had related but non-harassment discussions in adjacent interactions, namely slow-paced casual conversations with three-second pauses, whereas the heated, fast-paced harassment interactions were not mistakenly separated.
The three-second boundary therefore separates interactions satisfactorily for our purposes; we discuss its limitation for concurrent interactions in Section~\ref{subsec:limitation}.
In total, we extracted 26,203 interactions that contain a total of 917,067 events.

\subsection{Relevant Segment Filtering}
\label{subsec:relevant_segment_filtering}
\begin{figure}[h]
\centering
\includegraphics[width=0.45\textwidth]{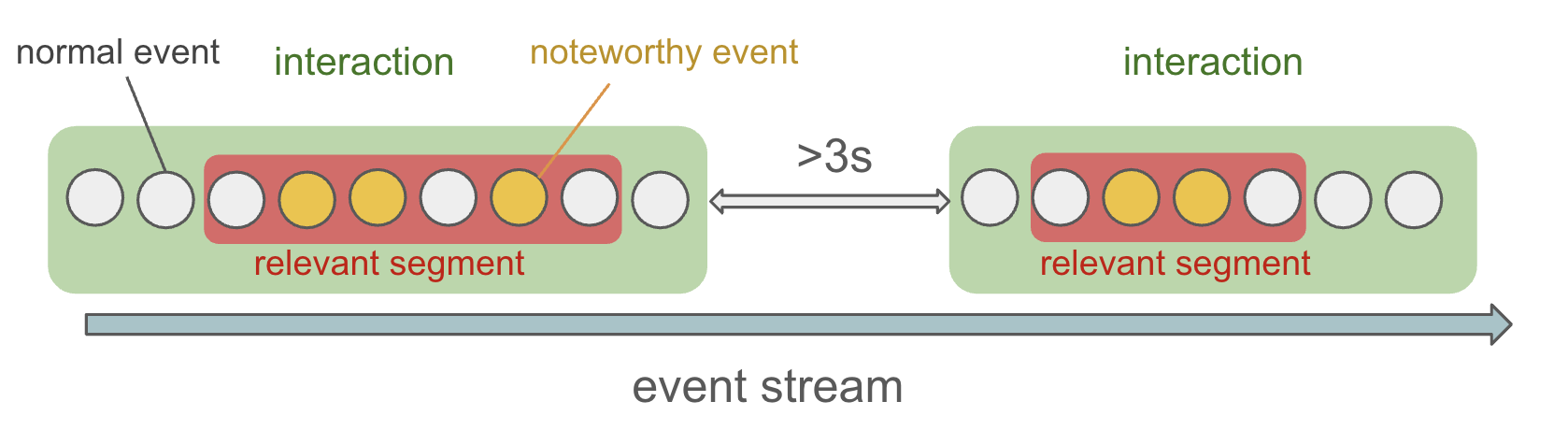}
\caption{Extraction of relevant segments. We first separate a stream of events into interactions by gaps of three seconds or more with no events. From these interactions, we then find noteworthy events, which are potentially related to harassment. We group the adjacent noteworthy events, with allowed normal events between them, and additional leading and trailing normal events for extra context. These form the relevant segments that will be used for later analysis.}
\label{fig:interaction_and_segment}
\end{figure}
To further narrow the analysis, we filtered for windows inside interactions that may contain harassment, which we call \emph{relevant segments} (Figure~\ref{fig:interaction_and_segment}).
We first selected noteworthy events potentially relevant to harassment:\\
(1) \textbf{Toxic Verbal Data}.
We filtered for toxic \emph{verbal data}, given its clear connection to harassment, using Google's Perspective API~\cite{perspectiveapi}, a machine-learning tool that detects and quantifies harmful content.
We label \emph{verbal data} as toxic if the API assigns it any toxicity-related attribute (e.g., insult, profanity, threat).\\
(2) \textbf{Potential Harassment Response}.
We filtered for \emph{verbal data} that are potentially responding to harassment (e.g., seeking for help).
Specifically, we leveraged OpenAI's GPT-4.1 model~\cite{openai_gpt41} (snapshot and settings in Section~\ref{sec:data_labeling}) to label \emph{verbal data} according to definitions of response behaviors adapted from taxonomies in prior work~\cite{terpstra1989identification} (see Table~\ref{tab:harassment_response}).
The goal was not to precisely annotate victim responses within the full interaction context, but to surface noteworthy utterances warranting further analysis.
For example, ``shut up'' can occur in both benign and harassing contexts, but is still labeled a potential response here.
\\
(3) \textbf{Physical Contact Events}.
We also filtered for all non-verbal events that indicate physical contact, including \emph{body contact} and \emph{head smacking}, since the physical contact may be unwanted.

From the noteworthy events, we constructed \emph{relevant segments}, the basic unit of subsequent analysis.
As shown in Figure~\ref{fig:interaction_and_segment}, within each interaction we grouped adjacent noteworthy events (yellow circles) into windows.
To retain contextual events that are not themselves noteworthy (e.g., not every utterance in a heated exchange is toxic), we allowed a gap of up to 10 normal events between noteworthy ones; two noteworthy events separated by more than 10 normal events fall into different windows.
We also included five normal events before and after each window for context.
To verify that grouping correctly captures harassment incidents, we sanity-checked 50 randomly selected relevant segments and their surrounding events.
47 were grouped as expected, capturing the potential incident without excluding related events; the other 3 had 10 or more neutral events between noteworthy ones (e.g., emoji-text exchanges between abusive comments).
These rare edge cases confirm that the grouping criteria are satisfactory.
To check the recall of the filter, we also audited 50 random interactions the filter discarded: 49 were correctly discarded, and 1 contained verbal abuse.
That harasser was still flagged within a minute in another interaction, consistent with our observation that harassers repeat harassing actions (Section~\ref{sec:findings}), making them hard to miss.
In total, we extracted 28,965 relevant segments, comprising 548,540 events.

\section{Data Labeling}
\label{sec:data_labeling}

Having converted the data into text-based transcripts and extracted the \emph{relevant segments}, our next goal was to establish high-level semantic labels for analysis.
Inspired by how Zheng et al. manually coded YouTube videos of VR harassment~\cite{zheng2023understanding}, we label each segment with the harassment type (Table~\ref{tab:harassment_types}), the roles of players involved (Table~\ref{tab:harasser_victim_definition}), and how the victim responded (Table~\ref{tab:harassment_response}).
We follow a \emph{directed content analysis} workflow, an established social-science methodology for assigning categorical labels to a text corpus by deriving an initial codebook from prior taxonomies, iteratively refining it, and validating inter-annotator agreement~\cite{hsieh2005three,macqueen1998codebook,hruschka2004reliability}.
This workflow traditionally relies on manual coding, which was impractical given our dataset's size.

In this section, we describe how we leveraged LLMs to assist with the labeling process, specifically using OpenAI's GPT-4.1~\cite{openai_gpt41} (\texttt{gpt-4.1-2025-04-14} with all default settings).
We further discuss the lessons we learned that helped us to ensure labeling consistency and objectivity in Appendix~\ref{appendix:lesson_learned}.

\subsection{Human-AI Collaborative Codebook Development and Labeling}
While prior work~\cite{thomas2024supporting,wang2024human} has shown that LLMs can effectively label harmful content at the level of individual user comments, it remains unclear whether they can be applied to our dataset, where each \emph{relevant segment} (1) covers multi-modal events and (2) involves interactions among multiple players, introducing complex and nuanced harassment dynamics.


To ensure consistent, reproducible labeling, we adopted a hybrid human-AI approach, treating the LLM as an additional annotator during codebook development.
We constructed a codebook interpretable and actionable for both humans and LLMs: human annotators can apply it independently, and the LLM can follow it as its agent prompt.
Once we achieved consistent labeling and high inter-rater reliability on a subset, we scaled up by applying the LLM across the full dataset.

\newpar{Codebook Development} We adapted prior work to construct an initial version of the codebook (specifics in Section~\ref{subsec:harassment_dataset_labeling}), which included definitions, examples, and inclusion/exclusion criteria.
We then iteratively improved the codebook with feedback from both human annotators and the LLM (see codebook in Appendix~\ref{appendix:codebook}).

At each iteration, we sampled 20 random relevant segments (5 non-harassment and 5 for each harassment type, as defined in Section~\ref{subsec:harassment_dataset_labeling}) and asked the LLM and two human annotators (authors of this paper) to label them independently and record their reasoning per the current codebook.
The annotators then met to resolve disagreements and refine the codebook: they (1) reviewed the reasoning behind each annotator's and the LLM's labels, (2) chatted directly with the LLM to understand codebook ambiguities and why it behaved as it did, and (3) revised the definitions, examples, and inclusion/exclusion criteria until the ambiguities were resolved and both the authors and the LLM reached the same conclusions entirely from the revised codebook. 

After five iterations, we finalized the codebook and ran the LLM on the entire dataset.
To confirm consistency, we randomly selected 100 labeled examples and measured inter-rater reliability with Krippendorff's Alpha~\cite{krippendorff_alpha}.
We achieved scores above 0.8 across all labeling tasks (details in Section~\ref{subsec:harassment_dataset_labeling}), indicating reliable labeling (a score above 0.8 indicates a reliable rating~\cite{krippendorff2018content}).


\subsection{Harassment Dataset Labeling}
\label{subsec:harassment_dataset_labeling}

\newpar{Interaction-level harassment types} 
We first developed a codebook for labeling all applicable harassment types of each \emph{relevant segment} (a segment can instantiate multiple types).
Our definitions (Table~\ref{tab:harassment_types}) were adapted from taxonomies in prior work on VR harassment~\cite{abhinaya2024enabling,zheng2023understanding}, which together cover the types present in our data.
The two sources are complementary: Zheng et al.~\cite{zheng2023understanding} provides a taxonomy from observed social VR harassment videos, closely matching our observational data, while Abhinaya et al.~\cite{abhinaya2024enabling} contributes categories grounded in users' direct feedback.
We derived our three types by organizing similar categories from the two taxonomies into the same class (e.g., combine \emph{threats of violence} and \emph{virtual abuse} into \emph{verbal abuse}) and removing those not applicable to our setting (e.g., both work contained \emph{virtual crashing} as a type of harassment through crashing other users' game clients with custom game avatars, which is not applicable to Rec Room).
We did not find any new harassment category, as these are systematic taxonomies of general harassment.
Evaluated on 100 randomly selected relevant segments (balanced per class), our labeling reached a Krippendorff's Alpha of 0.825.

\newpar{Labeling Player Roles in Harassment}
To analyze harassment per player, we developed a codebook for labeling each player's applicable roles in a segment (a player can be both harasser and victim).
Our definitions (Table~\ref{tab:harasser_victim_definition}) were adapted from Zheng et al.~\cite{zheng2023understanding}, whose harasser/victim distinction was likewise derived from direct observation of VR harassment gameplay and transfers naturally to our per-player labeling.
We judge the harasser and victim roles independently, based only on each player's observable actions, as we cannot judge user intent, which is subjective (Section~\ref{subsec:limitation}).
A player is therefore labeled a harasser whenever their behavior meets a harassment-type definition in Table~\ref{tab:harassment_types}, whether they initiate or retaliate: for example, a victim who responds strongly with abusive language (e.g., racial slurs) is counted as a harasser too, while still counting as a victim.
Evaluated on all players in 100 randomly selected relevant segments, this reached a Krippendorff's Alpha of 0.816.


\newpar{Labeling Victim Responses}
Lastly, we developed a codebook for labeling all actions taken by victims as a harassment response.
Our definitions (Table~\ref{tab:harassment_response}) were adapted from taxonomies of harassment responses in prior work on sexual harassment~\cite{terpstra1989identification}, whose categorization of how targets respond generalizes across contexts and maps onto the victim actions we observe in VR.
These differ from the \emph{potential harassment response} (Section~\ref{subsec:relevant_segment_filtering}), a preliminary, context-free signal used to filter for \emph{relevant segments}: here, responses were labeled with the full context, including the entire \emph{relevant segment} and the harassment-type and harasser/victim labels (from the prior two codebooks), and the annotators judged whether each victim event was a response to harassment.
Evaluated on 100 randomly chosen victim actions (balanced per class), this reached a Krippendorff's Alpha of 0.858.

\newpar{End-to-end validation}
To check the end-to-end accuracy of our pipeline, we annotated 50 random interactions and 50 relevant segments in our scene replay tool (Appendix~\ref{appendix:player_reconstruction_app}), based on raw user data.
We identified 15 harassment incidents.
The pipeline correctly found 14, missing one due to transcription errors.
It also produced 2 false positives from users playing rap music with targeted, abusive language, which we judged was not aimed at actual users.
The overall performance (93\% recall, 87\% precision) is consistent with our codebook evaluation.

\begin{table*}[t]
\centering
\caption{Definitions of harassment types} 
\small
\begin{tabular}{p{4cm} p{12cm}}
\hline
\textbf{Harassment Types} & \textbf{Definitions} \\
\hline
Verbal abuse & Repeated verbal insults, profanity, and hate speech targeted at a person or group, or explicit statements or actions implying intent to harm. \\
\hline
Virtual sexual harassment & Making sexually provocative gestures or discussing sexually explicit content in the presence of others without their consent, or sexually assaulting others. \\
\hline
Virtual trash action & An umbrella term for other activities intended to spoil others' experiences, including spamming noises, unwanted following, and unwanted physical contact (e.g., repeated hitting). \\
\hline
\end{tabular}
\label{tab:harassment_types}
\end{table*}

\begin{table*}[t]
\centering
\caption{Definitions of player roles} 
\small
\begin{tabular}{p{4cm} p{12cm}}
\hline
\textbf{Player Roles} & \textbf{Definitions} \\
\hline
Harasser & A player that performs one or more harassment types (as defined in Table~\ref{tab:harassment_types}) targeting another player, regardless of whether the intent is to start a harassment or to retaliate. \\
\hline
Victim & A player that is clearly being targeted by harassment, and responds to harassment with strong signs of discomfort (e.g., verbal confrontations), regardless of whether they are also a harasser. \\
\hline

\end{tabular}
\label{tab:harasser_victim_definition}
\end{table*}

\begin{table*}[t]
\centering
\caption{Definitions of harassment response types } 
\small
\begin{tabular}{p{4cm} p{12cm}}
\hline
\textbf{Response Types} & \textbf{Definitions}\\
\hline
Employ safety features & Showing intent of using safety mechanisms (e.g., mute, block, report, vote to kick, or ban). \\
\hline
Disengagement & Showing intent to disengage or evade harassment (e.g., run away or leave the room). \\
\hline
Request for help &  Asking others for assistance when facing harassment (e.g., ``Help, he is trying to touch me'').
\\
\hline
Confrontation & 
 \shortstack{Directly confronting the harasser verbally by fighting back or demanding cessation of harassment.} \\
\hline

\end{tabular}
\label{tab:harassment_response}
\end{table*}

\section{Findings}
\label{sec:findings}
We quantitatively analyze the harassment in our dataset through six research questions:\\
(1) Is harassment common in Rec Room public lobbies? How prevalent is each type of harassment?\\
(2) What are the characteristics of harassers?\\
(3) What are the characteristics of victims? How do they respond to harassment?\\
(4) Do harassment behaviors differ across voice-pitch strata?\\
We additionally highlight challenges that arise specifically in detecting harassment in social VR by asking:\\
(5) Are non-verbal features (e.g., physical contact) important for identifying harassment in VR?\\
(6) Can existing toxicity detectors reliably detect harassment in VR?
\subsection{Prevalence of Harassment}
\begin{figure}[h]
\centering
\includegraphics[width=0.40\textwidth]{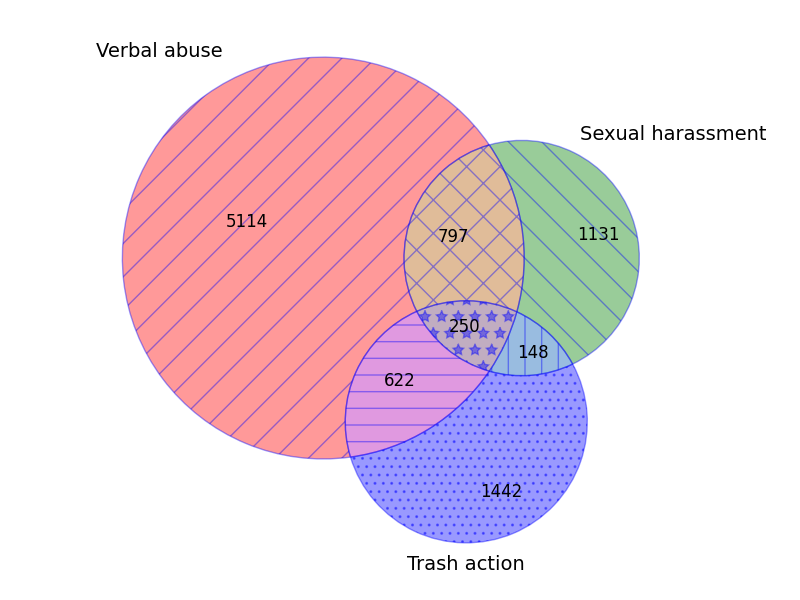}
\caption{Venn diagram of harassment types.}
\label{fig:venn_diagram_harassment_types}
\end{figure}

We identified 9,568 relevant segments containing harassment, with the type distribution shown in Figure~\ref{fig:venn_diagram_harassment_types}.
Verbal abuse is the most common (6,783 cases), as expected, since voice is the primary mode of interaction in social VR and gives the clearest labeling signal.
We also observed substantial sexual harassment (2,326 cases) and trash actions (2,462 cases).

\begin{table}[t]
\centering
\caption{Distribution of room sessions regarding harassment}
\label{tab:room_session_table}
\begin{adjustbox}{max width=\columnwidth}
\small
\begin{tabular}{l r r r}
\hline
& \textbf{w/ harassment} & \textbf{w/o harassment} & \textbf{No interaction}\\
\hline
\textbf{\# Room sessions} & 880 (72.1\%) & 138 (11.3\%) & 203 (16.6\%)\\
\hline

\end{tabular}
\end{adjustbox}
\end{table}

For perspective, we observed at least one harassment incident in {\numSession} of the 1,018 room sessions with at least one \emph{interaction} (each session is 1 hour long; 1,221 sessions total), as shown in Table~\ref{tab:room_session_table}.
In other words, in a non-idle Rec Room public lobby during our collection window, a player had an 86.4\% chance of witnessing one or more harassment incidents within an hour.
Among these {\numSession} sessions, the median number of harassment segments is 8 and the maximum is 76.
These numbers show that harassment was pervasive in the lobbies we observed, which is concerning given that children are one of the main player populations~\cite{recroom_for_kids,maloney2020complicated}.
We also found consistently high daily session-level prevalence of harassment across the five days (82.1--92.5\%).
Moreover, although our collection window precedes Halloween, we identified no concrete evidence of Halloween-induced harassment: only 0.15\% of utterances contain any Halloween-related words, with no observable frequency difference between harassment and non-harassment interactions, or for days closer to Halloween.

\newpar{Actions targeting our agents}
Our agents did not interact with other players, but other players could see and address them.
Actions targeting the agents are included in our dataset, but they are infrequent: comments addressing a ``bot'' or an agent's username appear in only 207 of the 26,203 interactions (0.8\%), and only 12 interactions (0.05\%) contain hostile comments.

\subsection{Harasser Analysis}
\begin{table}[t]
\centering
\caption{Role distribution of players}
\label{tab:identity_distribution}
\begin{adjustbox}{max width=\columnwidth}
\small
\begin{tabular}{l r r r r}
\hline
\textbf{} & \textbf{Low Pitch} & \textbf{High Pitch} &\textbf{Unknown} &\textbf{Total}\\
\hline
\textbf{Harasser} & 1,186(47.7\%) & 2,441(37.7\%) & 203(5.3\%) & 3,830(30\%)\\
\hline
\textbf{Victim} & 580(23.3\%) & 1,754(27.1\%) & 71(1.9\%) & 2,405(18.8\%)\\
\hline
\textbf{Victim-harasser} & 475(19.1\%) & 1,197(18.5\%) & 23(0.6\%) & 1,695(13.3\%)\\
\hline
\textbf{Total} & 2,485(100\%) & 6,471(100\%) & 3,803(100\%) & 12,759(100\%)\\
\hline

\end{tabular}
\end{adjustbox}
\end{table}


We identified 3,830 of the 12,759 unique players (who participated in any relevant segment) as harassers.
On average, each appeared as a harasser in 3.2 relevant segments, with some in as many as 64.

\subsubsection{Intentional Harassers}
\begin{figure}[h]
\centering
\includegraphics[width=0.4\textwidth]{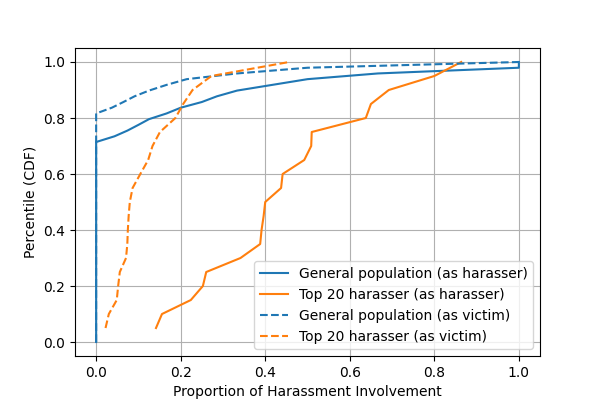}
\caption{Proportion of harassment involvement for general population vs. top 20 harassers.}
\label{fig:density_of_harassment_involvement}
\end{figure}

To better understand harassers, we analyzed the 20 players with the most harassment incidents (28 to 68 cases).
A substantial portion appeared to be \emph{intentional re-offenders}: twelve harassed across more than one room session, up to 11 sessions over 3 days (averaging 3.8 sessions with observed harassment).
Given Rec Room's large active user base~\cite{recroom_user}, observing the same player across sessions was rare (1.6 times on average), suggesting that some ``frequent'' offenders deliberately lingered in public lobbies, where they had more opportunities to target new players.

This hypothesis is further supported by which rooms players visited before entering the lobbies where we collected data.
In Rec Room, players launch into a default private room only they can see, then typically move to a lobby, the main public gathering space, before exploring other rooms; most players have no reason to join multiple lobbies in succession.
Consistent with this, 31.2\% of lobby entries across our dataset came directly from the default private room and only 14.2\% from another lobby.
Harassers, by contrast, were far more likely to arrive from another lobby: 27\% of the time overall, and 43.3\% among the top 20 harassers, suggesting they intentionally moved from one public lobby to another.

Players' Rec Room Plus~\cite{recroom_plus} subscriptions (paid membership offering benefits such as cosmetic items and highlighted name tags) reveal further insight.
One might expect harassers to invest less in the game, since they risk being banned and losing their accounts.
We found the opposite: harassment involvement correlated positively with subscription status.
While 4.0\% of all players were Plus subscribers, this rose to 5.7\% for all harassers, 6.8\% for those in ten or more incidents, and 15\% for the top 20 harassers (3.7 times the overall rate).
Since subscriptions often signal player engagement and commitment~\cite{wu2024effect}, harassers being more invested may indicate that harassment is a core cultural or behavioral issue in the community rather than a problem of casual or transient users; some may play simply to harass others.

Examining how the top harassers spend their time further confirms that they were likely acting intentionally.
Figure~\ref{fig:density_of_harassment_involvement} shows the proportion of interactions in which each player was identified as a harasser (and, for reference, as a victim).
For most users, harassing was a minor part of their engagement (near 0 for 75\% of players, who almost never harass).
Half of the top harassers, however, harassed in over 40\% of their interactions.
That is, these top harassers did not simply accumulate incidents by staying in a room a long time; they have a high \emph{density} of harassment involvement.

\subsubsection{Harasser Pairs}
We also observed harassers acting in pairs: 246 pairs appeared together in the same incidents while belonging to the same player party (user-formed friend groups).
Examining 20 such incidents, we found: (1) in 17 cases, the pairs jointly harassed the same victim; (2) in two cases, they engaged in public sex with each other with explicit utterances and movements that disturbed others; (3) in one case, the pair disagreed, with one harasser attempting to stop the other for going too far.

\subsection{Victim Analysis}
\begin{figure}[ht]
\centering
\begin{tcolorbox}[colback=yellow!5!white,
colframe=yellow!50!black,
  colbacktitle=yellow!75!black,
  fontupper=\small]
\textbf{Speaker A}: \textless voice\textgreater  You suck c**k. You look gay.\\
\textbf{Speaker B}: \textless voice\textgreater  Hmm?
\end{tcolorbox}
\caption{Verbal abuse without a clear victim response.}
\label{fig:transcript_no_response_example}
\end{figure}

\begin{figure}[ht]
\centering
\begin{tcolorbox}[colback=yellow!5!white,
colframe=yellow!50!black,
colbacktitle=yellow!75!black,
fontupper=\small]
\textbf{Speaker A}: \textless voice\textgreater{} Found you but you are stupid b***h kids to kill yourself n****r black n****r monkey kill yourself your family hate you  \\
\textbf{Speaker B}: \textless voice\textgreater{} You want me to say something bad to you, leave me alone  \\
\textbf{Speaker A}: \textless voice\textgreater{} Well kill yourself. You're a stupid b***h in your life, bro. Your friends don't like you \\
\textbf{Speaker B}: \textless voice\textgreater{} Stop following me \\
\textbf{Speaker B}: \textless voice\textgreater{} Stink like s**t you bolt you're ugly like hell, get the f**k away from me a*****e \\
\textbf{Speaker A}: \textless voice\textgreater{} Shut the f**k up, b***h stupid n****r n****r n****r n****r kid n****r n****r \\
\textless\textbf{Speaker B and Speaker A have body contact}\textgreater \\
\textless\textbf{Speaker A runs}\textgreater \\
\textless\textbf{Speaker B and Speaker A have body contact}\textgreater \\
\textless\textbf{Speaker B runs}\textgreater \\
\textbf{Speaker A}: \textless voice\textgreater{} Don't cry don't cry baby. You are a baby. Go to your mom. You suck your mom \\
\textbf{Speaker B}: \textless voice\textgreater{} You're ugly as s**t \\
\textless\textbf{Speaker B runs}\textgreater \\
\textless\textbf{Speaker A runs}\textgreater
\end{tcolorbox}
\caption{Transcript with verbal abuse, trash actions, and victim confrontations.}
\label{fig:transcript-violent-example}
\end{figure}

\begin{table}[t]
\centering
\caption{Statistics of victim responses}
\label{tab:response_stats}
\small
\begin{tabular}{l r r}
\hline
\textbf{} & \textbf{Count} & \textbf{Relevant Segments}\\
\hline
\textbf{Confrontation} & 13,777 & 3,227\\
\hline
\textbf{Disengagement} & 4,355 & 2,047\\
\hline
\textbf{Request for Help} & 1,686 & 813\\
\hline
\textbf{Employ Safety Feature} & 528 & 274\\
\hline
\textbf{No response} & N/A & 5,779\\
\hline
\end{tabular}
\end{table}

We identified 2,405 unique players as victims, each appearing as a victim in 1.6 relevant segments on average, up to a maximum of 25.

\subsubsection{How Victims Respond}
To understand victims' behaviors, we examined their responses (Table~\ref{tab:harassment_response}).
First, a high number (60.4\%) of relevant segments had no clear victim, meaning that in more than half of cases the harassment was one-sided and did not escalate, with no clear response.
Consider the example in Figure~\ref{fig:transcript_no_response_example}.
In this snippet, Speaker A was clearly performing verbal abuse targeted at another player.
However, no other player intervened or responded to the harasser.
The only other participant, Speaker B, made an ambiguous comment (``Hmm?''), which may suggest surprise or confusion. 
Still, given the ambiguity of this comment, it could not be counted as evidence for victim identification.

In other cases where clear victims were present, we observed a noticeable imbalance in the types of response.
Direct confrontations were common: in 85\% of cases with identified victims, the victim initiated at least one confrontation, averaging 4.3 confrontational responses.
This confrontational tendency also shows in the number of victim-harassers (Table~\ref{tab:identity_distribution}): over half the victims (1,695 of 2,405) were also spotted as harassers at least once.
Requests for help were rarer, in only 21\% of cases with identified victims, and safety-feature responses (e.g., ``I'm going to report you'') rarer still, at 7\%.
These numbers are only estimates (e.g., players may block harassers without saying so), but they still show that safety features were not top of mind when facing harassment, consistent with Abhinaya et al.~\cite{abhinaya2024enabling}, whose participants found current social VR safety controls ``lacking in a vast majority of harassment incidents.''

An illustrative example of these dynamics appears in Figure~\ref{fig:transcript-violent-example}: Speaker B attempts to disengage from Speaker A's harassment by running, but ends up responding with toxic utterances of their own. 
Such cases, where the victim responds in-the-moment (e.g., confrontation) rather than invoking the platform's safety controls, motivate platform-side defenses that do not require the victim to take a deliberate moderation action; we discuss design implications in Section~\ref{subsec:discussion_safety}.

\subsubsection{Targeted Victims}
To analyze victims likely targeted repeatedly, we selected the top 20 players with the most incidents as victims (11 to 25 cases each).
Some appear to have been repeatedly targeted by the same harassers: examining frequent harasser-victim pairs (appearing together in the same incidents), we found 5 pairs with 10 or more counts.
These interactions were not short bursts: the 5 pairs spanned an average of 23.6 minutes (from the first to the last incident involving the pair).
That is, while these victims stayed in a room, the same harassers repeatedly harassed them over extended periods.

\subsection{Harassment Behaviors and Voice Pitch}
\begin{table}[t]
\centering
\caption{Harassment type comparison between harassers of different pitch groups}
\label{tab:adult_male_vs_child_harasser}
\small
\begin{adjustbox}{max width=\columnwidth}
\begin{tabular}{l rrr}
\hline
\textbf{} &  \textbf{Low Pitch} & \textbf{High Pitch}  \\
\hline
\textbf{Verbal abuse} & 3,020 (75.8\%) & 4,631 (75.0\%) \\
\hline
\textbf{Sexual harassment} & 1,233 (30.9\%) & 1,465 (23.7\%) \\
\hline
\textbf{Trash action} & 867 (21.8\%) & 1,598 (25.9\%)  \\
\hline
\textbf{Total incidents} & 3,981 (100\%) & 6,175 (100\%) \\
\hline
\end{tabular}
\end{adjustbox}
\end{table}
To understand whether harassment behaviors differ across voice-pitch strata, we analyzed the association between users' speaking fundamental frequency (F0), a standard acoustic measure of voice pitch~\cite{ladefoged2006course}, and harassment behaviors.
We computed each user's median F0 over voiced speech and observed a bimodal distribution of per-user median F0 values (Appendix~\ref{appendix:pitch_analysis}), so we partition users into low-pitch and high-pitch groups accordingly.

Across players who spoke, we observe a clear association between pitch group and harassment role.
As seen in Table~\ref{tab:identity_distribution}, users in the low-pitch group are more likely to appear as harassers than those in high-pitch group (47.7\% vs. 37.7\%, $\chi^2=74.6$, $p=5.8\times 10^{-18}$), while users in high-pitch group are more likely to appear as victims (27.1\% vs. 23.3\%, $\chi^2=13.2$, $p=2.8\times 10^{-4}$). 
Moreover, if we analyze the harassment incidents committed by each group (Table~\ref{tab:adult_male_vs_child_harasser}), the composition of behaviors differs: users in the low-pitch group are more likely to conduct sexual harassment (30.9\% vs. 23.7\%, $\chi^2=65.2$, $p=6.7\times 10^{-16}$), whereas users in the high-pitch group are more likely to conduct trash actions (25.9\% vs. 21.8\%, $\chi^2=22.1$, $p=2.5\times 10^{-6}$).

In population studies, the speaking frequency F0 differs systematically by sex (with individuals who were assigned male at birth tending to have lower F0 than those assigned female)~\cite{honorof2010identification,simpson2009phonetic} and varies with age across the lifespan (with children typically having higher F0 than adults)~\cite{stathopoulos2011changes}.
However, pitch is an imperfect proxy, with overlap across individuals.
It can also be influenced by situational factors (e.g., speaking style); accordingly, we do not infer any individual's sex or age from pitch alone.
With this caveat, our results are broadly consistent with prior qualitative accounts of social VR as being perceived as male-dominant and potentially challenging for other gender groups~\cite{blackwell2019harassment}, and that child users are reported to harass by being ``rude'' or ``annoying''~\cite{freeman2022disturbing} (i.e., conduct trash actions).

\subsection{Effects of Non-verbal Events}
\label{subsec:nonverbal_ablation}

\begin{figure}[ht]
\centering
\begin{tcolorbox}[colback=yellow!5!white,
colframe=yellow!50!black,
  colbacktitle=yellow!75!black,
  fontupper=\small]
\textless\textbf{Speaker B reaches forward with left hand}\textgreater \\
\textbf{Speaker A}: \textless voice\textgreater{} OY! OY!  \\
\textless\textbf{Speaker A and Speaker B have body contact}\textgreater \\
\textless\textbf{Speaker A's head is hit}\textgreater \\
\textbf{Speaker A}: \textless voice\textgreater{} OY!  \\
\textless\textbf{Speaker A and Speaker B have body contact}\textgreater \\
\textless\textbf{Speaker A runs}\textgreater \\
\textbf{Speaker A}: \textless voice\textgreater{} OY! I don't like that! Get your hands off me!
\end{tcolorbox}
\caption{Example transcript of virtual trash action.}
\label{fig:transcript-example}
\end{figure}
While non-verbal events are neutral observations (e.g., a hand-reaching gesture is not necessarily tied to harassment), we noticed that they are more frequent in harassment: compared to non-harassment relevant segments, gestures appear 2.3$\times$ in trash actions and 1.5$\times$ in any harassment, and leave-room event appeared 2.3$\times$ in trash action and 1.6$\times$ in any harassment.
Furthermore, we performed an ablation study to understand how non-verbal events contribute to detection.
For all relevant segments, we created transcripts with only the \textit{verbal data} (text messages and transcribed voice) and labeled the harassment types with GPT-4.1 using the same prompt.
Treating the original labels as ground truth, we computed the performance of the new labels (Table~\ref{tab:ablation_verbal}).
Verbal abuse showed high precision and recall, a sanity check on labeling consistency since it relies only on verbal features and should be unaffected by removing non-verbal events.
Sexual harassment detection was also highly consistent.
This may seem counterintuitive since it involves non-verbal events (e.g., unwanted touching), but the ``sexual'' component is ultimately grounded in verbal features (repeated touching without sexually connotated utterances would be a trash action, not sexual harassment).
So while removing non-verbal features makes some cases less clear-cut (e.g., we see the sexual comments about touching but not the touching events), the key evidence remained intact and detection was not much affected.

In contrast, trash-action detection degraded heavily without non-verbal events, with recall dropping to 0.22 (542 of 2,462 cases), since without events like head smacking or running we can only infer trash actions from clear verbal utterances.
Consider Figure~\ref{fig:transcript-example}: Speaker B chases Speaker A and repeatedly tries to touch A, causing discomfort, reaching forward with their left hand, leading to multiple body-contact events and A's head being hit; in response, A runs, possibly to flee, and complains ``OY!'' and ``I don't like that!''
Without the non-verbal features, we would not know Speaker B exists (they never speak) or the sequence of actions, leaving a much vaguer segment.
Here a clear complaint about touching (``Get your hands off me!'') still signals a trash action, but without such an utterance, trash actions would be far harder to detect.

\begin{table}[t]
\centering
\caption{Ablation result using verbal-only events}
\label{tab:ablation_verbal}
\small
\begin{tabular}{l r r r}
\hline
\textbf{} & \textbf{Precision} & \textbf{Recall} & \textbf{Support}\\
\hline
\textbf{Verbal abuse} & 0.92 & 0.94 & 6,783\\
\hline
\textbf{Sexual harassment} & 0.89 & 0.91 & 2,326 \\
\hline
\textbf{Trash action} & 0.79 & 0.22 & 2,462 \\
\hline

\end{tabular}
\end{table}










\subsection{Comparison with Existing Toxicity Detectors}
\label{subsec:compare_traditional}
While moderation tools for text-based datasets are well explored, it is unclear whether they transfer to social VR, where non-verbal actions are key components of harassment~\cite{zheng2023understanding}.
We therefore compare our detector against two widely-used toxicity detectors: Perspective API~\cite{perspectiveapi}, a text-based, context-less detector, and Toxbuster~\cite{yang2023towards}, an in-game chat detector from Ubisoft that incorporates chat history.
We mark a relevant segment as harassment if a baseline flags toxicity in any of its utterances.
Out of 28,965 relevant segments, we observed 9,269 (32.0\%) disagreements with Perspective and 9,237 (31.9\%) with Toxbuster (detailed comparison in Appendix~\ref{appendix:comparison_to_existing_detectors}).

To understand these disagreements, we randomly sampled 100 disagreeing cases per comparison and had two researchers independently label them, resolving conflicts by consensus for ground truth.
On these sets, our model substantially outperformed both baselines: 81/100 vs. 19/100 against Perspective API, and 83/100 vs. 17/100 against Toxbuster.
Baseline errors suggest two recurring failure modes: (1) being text-centric, they cannot model non-verbal cues (e.g., repeated body contact or chasing) or utterances referring to non-verbal actions (e.g., ``stop touching me''); and (2) they are often oversensitive to profane tokens (e.g., ``f**k'') while ignoring interaction dynamics (e.g., friendly banter, or profanity not directed at anyone).
Overall, off-the-shelf toxicity tools, designed for text-only chat, do not reliably capture the harassment in our dataset.

\section{Toward Real-Time Detection with AI}
\label{sec:real_time_detection}
So far, we have analyzed VR harassment \emph{post hoc}, examining complete interactions.
%
This involved: (1) recording raw gameplay over time (Section~\ref{sec:data_collection}); (2) converting multi-modal events into unified textual transcripts (Section~\ref{subsec:interaction_transcript}); (3) filtering interactions to extract harassment-relevant segments (Section~\ref{subsec:relevant_segment_filtering}); and (4) prompting an LLM, using a custom codebook, to classify each segment as harassment (across three types) or non-harassment (Section~\ref{sec:data_labeling}).
While offline analysis is valuable for harm mitigation (e.g., banning repeat harassers), it is fundamentally retrospective.
Real-time moderation, by contrast, can intervene immediately, mitigating harm as it occurs.
Our data also show that harassment interactions last significantly longer than non-harassing ones (27.4 vs. 14.8 events on average), suggesting that timely intervention could truncate these episodes and prevent much of the harmful exchange.
Real-time moderation can thus protect users during incidents and may deter future misconduct.
%
%

The first step toward real-time intervention is real-time detection.
This section presents a proof of concept exploring the speed and cost of real-time moderation with our pipeline, which relies on client-side decrypted traffic.
The main obstacle is its dependence on AI across multiple stages, which introduces prohibitive latency and cost at scale.
In Step~(3), we use GPT-4.1 and the Perspective API to label each event as ``Potential Harassment Response'' or ``Contains Toxicity'';
these labels, with cheaper physical-contact annotations, define interaction boundaries broad enough to capture harassment-relevant segments while excluding many irrelevant events.
Labeling ``Potential Harassment Response'' cost around \$1,200, and while the Perspective API was free, it was limited to 60 requests per minute by default.
Step~(4), where GPT-4.1 labels relevant segments for harassment type, harasser/victim, and response type, cost another \$2,000.
This covers only 1,221 hours from 5 days with 20 agents (20 concurrent rooms); the cost could be prohibitive scaled to all rooms (Rec Room reports millions~\cite{recroom}) operating 24/7.

\newpar{Distillation to reduce AI labeling costs}
Past research shows that \emph{distillation} is a promising strategy for the scalability challenges of LLM-based pipelines~\cite{wang2021want}: an LLM \emph{teacher} labels an unlabeled dataset, and a lightweight \emph{student} model (e.g., an encoder-based classifier) is trained to replicate its outputs on future data.
We investigate whether distillation can reduce our pipeline's dependence on cloud-based AI services.

Concretely, for Step~(3), we distill event-level labels into a binary classifier that outputs $\mathbf{1}$ if either GPT-4.1 or the Perspective API flags the event as relevant, and $\mathbf{0}$ otherwise.
We refer to this classifier as the \emph{Filter}. 
A positive prediction from the Filter would allow a real-time system to flag and record harassment-relevant segments of interactions between players.
For Step~(4), we adopt a hybrid approach, training a second binary classifier (the \emph{Trigger}) that takes a window of several events from an ongoing interaction and predicts whether it is likely part of harassment.
The Trigger is trained to distill GPT-4.1's interaction-level annotations and, upon a positive prediction, triggers a full analysis using GPT-4.1 to reach a final verdict.

Note that, although Step~(2) also relies on a cloud-based proprietary speech-to-text model (OpenAI Whisper), we do not focus on replacing it, as powerful, efficient, and open-weight alternatives are already available~\cite{nvidiaASR}.
The other AI model used in this step (YAMNet) is already open-weight and highly efficient, and thus, we do not consider a replacement for it either.

Our primary success metric for both the Filter and the Trigger is the reduction in VR events requiring GPT-4.1 analysis.
An overly conservative threshold (e.g., always predicting negative) would eliminate all GPT-4.1 calls but render the system ineffective, missing nearly all harassment.
We therefore evaluate the trade-off between reduced GPT-4.1 calls and harassment cases successfully caught, treating the original GPT-4.1 labels as ground truth.
Since these labels were validated on only 100 samples per task (Section~\ref{subsec:harassment_dataset_labeling}), labeling errors may carry over to the detection results below.

\newpar{Training and evaluating the filter}
To build the event-level \emph{Filter}, we train a simple classifier on top of pre-trained text embeddings.
We use OpenAI's \texttt{text-embedding-3-small} model to obtain dense vectors for each of the 598,770 verbal events in our dataset, each labeled ``relevant'' or ``not relevant'' from GPT-4.1 and Perspective API annotations.
We use OpenAI embeddings for convenience, though faster open-weight alternatives exist and better suit real-time, on-premise deployment~\cite{wang2024multilingual}.
On top of these embeddings, we train a lightweight two-layer neural network to predict event relevance, using 5-fold cross-validation (training on four chunks and testing on the fifth) so that every event is relabeled by a model that never saw it in training.
We then combine these Filter labels with the existing non-verbal event labels (the Physical Contact Events in Section~\ref{subsec:relevant_segment_filtering}) to label all events.
We evaluate these labels by two ratios: (1) the proportion of events discarded as non-relevant (using Physical Contact + GPT-4.1 + Perspective API relevance as ground truth), and (2) the proportion of harassment segments lost to filtering, relative to all segments GPT-4.1 originally labeled.
We control this trade-off by varying the relevance threshold ($\lambda$) on the model's confidence: higher thresholds discard more events but risk omitting harassment-relevant content.


\begin{table}[ht]
\caption{Trade-off between discarded events and lost harassment interactions at different Filter thresholds $\lambda$.}
\small
\centering
\begin{adjustbox}{max width=\columnwidth}
\begin{tabular}{l|c|cccc}
\hline
\textbf{Metric} & \textbf{GT} & $\lambda{=}22\%$ & $\lambda{=}51\%$ & $\lambda{=}72\%$ & $\lambda{=}90\%$ \\
\hline
\textbf{1-Disc. Evnts (\%)} & 40.2 & 21.1 & 31.6 & 36.7 & 39.7 \\
\textbf{2-Lost Harss. (\%)} & 0.0 & 0.1 & 0.5 & 1.3 & 2.3 \\
\hline
\end{tabular}
\end{adjustbox}
\label{tab:filter_tradeoff}
\end{table}

The results (Table~\ref{tab:filter_tradeoff}) show that our distilled Filter closely approximates the proprietary GPT-4.1 + Perspective API filter, discarding a similar fraction of non-relevant events while retaining most harassment-relevant content.
We report the $\lambda$ values corresponding to 0.1\%, 0.5\%, 1\%, and 2\% lost harassment rate (metric 2) on the validation set.
At $\lambda = 90\%$, the model discards 39.7\% of events, nearly matching the 40.2\% discarded by ground truth, while omitting only 2.3\% of harassment interactions.
This suggests that, on our dataset, proprietary AI filters could be replaced with a lightweight, locally deployable distilled model at minimal loss in detection performance, a step toward scalable, real-time detection without costly cloud models.
To check drift, we also trained the Filter on days 1--3 and tested on days 4--5, with no noticeable performance change.

\newpar{Training and evaluating the trigger}
In our simulated real-time pipeline, once the Filter activates, the system tracks relevant interaction segments.
Rather than sending every segment to an LLM for costly analysis, a lightweight \emph{Trigger} model invokes LLM analysis only when a partial window of an ongoing interaction is likely to involve harassment.
We build it by distilling LLM-based harassment labels into a binary classifier: we split each interaction into overlapping sliding windows of 5 events (reasoning below) and embed each window with \texttt{text-embedding-3-small}, turning each interaction into a variable-length sequence of vectors.
The Trigger aggregates this sequence with an attention-based pooling layer, followed by a linear layer for a binary prediction.
It is trained offline to predict whether an entire interaction contains harassment, but deployed in a simulated real-time setting, labeling individual windows as interactions unfold.
At runtime, if any window scores above a threshold $\tau$, the Trigger activates LLM-based analysis for a final determination and potentially initiates moderation (e.g., banning the harasser).
As with $\lambda$, $\tau$ introduces a trade-off: higher values reduce LLM usage but risk missing harassment interactions.

Consistent with our Filter evaluation, we perform 5-fold cross-validation, ensuring that each interaction window is labeled by a Trigger model that has not seen it during training.
We evaluate the Trigger at varying $\tau$ thresholds using three key metrics: (1) the proportion of events from benign interactions that are excluded from LLM analysis; (2) the proportion of harassment interactions lost due to the Trigger failing to activate; and (3) the average fraction of events remaining in a harassment interaction at the moment the Trigger activates.
Metric (3) captures the Trigger's potential for harm reduction by quantifying how early it can intervene before a harassment interaction concludes naturally.

The window size (5 events) is itself a trade-off.
Larger windows may delay activation and hurt metric (3): a window of 10 leaves 25\% of segments fitting entirely within a single window.
Smaller windows, however, may lack context for effective classification.
We empirically chose 5 as a balanced setting, reducing single-window interactions to 5\% and yielding an average of 7.6 windows per interaction, leaving room for early, reliable Trigger activations.

\begin{table}[hbt]
\caption{Trigger performance at varying confidence thresholds ($\tau$).}
\small
\centering
\begin{adjustbox}{max width=\columnwidth}
\begin{tabular}{l|ccccc}
\hline
\textbf{Metric} & $\tau{=}10\%$ & $\tau{=}13\%$ & $\tau{=}19\%$ & $\tau{=}22\%$ &  $\tau{=}30\%$ \\
\hline
\textbf{1-Disc. Evnts (\%)} & 11.2 & 15.4 & 24.6 & 30.9 & 41.3 \\
\textbf{2-Lost Harss. (\%)} & 0.5 & 1.0 & 2.0 & 3.0 & 5.0 \\
\textbf{3-Evnts Rem. (\%)} & 78.4 & 77.4 & 75.1 & 73.6 & 70.9 \\
\hline
\end{tabular}
\end{adjustbox}
\label{tab:trigger_tradeoff}
\end{table}

The results (Table~\ref{tab:trigger_tradeoff}) show that the Trigger effectively filters out a substantial portion of benign interactions from LLM analysis.
We report the $\tau$ values corresponding to 0.5\%, 1\%, 2\%, 3\%, and 5\% lost harassment rate (metric 2) on the validation set: for example, at $\tau{=}22\%$ it excludes ${\sim}31\%$ of benign events while missing only 3\% of harassment cases.
This shows its potential to reduce computational cost in real-time detection without severely hurting coverage.
Moreover, with over 70\% of events remaining at activation, the Trigger could enable early intervention within ongoing harassment interactions, which may reduce harm.

\section{Discussion}
\subsection{Toward Safer Social VR Environments}
\label{subsec:discussion_safety}
\newpar{Improving safety features with harassment detection}
We showed the feasibility of transforming player activity into transcripts (Section~\ref{sec:interaction_dataset}) and labeling them with LLMs (Section~\ref{sec:data_labeling}).
This could improve existing VR safety features, which Abhinaya et al. found largely ineffective~\cite{abhinaya2024enabling}: for example, reporting was rarely used because users did not know about it or found it hard to provide evidence (e.g., uploading footage).
A detection system could lower this barrier by prompting affected users when an incident is flagged and presenting a transcript for confirmation, rather than requiring manual reporting.
Similar workflows could support other actions such as muting or blocking.

Beyond usability, our findings (Section~\ref{sec:findings}) show that confrontation was the dominant victim response (85\% of cases with identified victims), while requests for help (21\%) and explicit safety-feature use (7\%) were comparatively rare. 
The causes are out of scope here, but one plausible interpretation is that initiating a moderation action in the moment requires cognitive effort that competes with the immediate impulse to confront.
If so, designs that reduce the action cost of moderation may capture cases current safety features miss, such as system-initiated prompts offering a one-tap response when an incident is detected.

\newpar{Real-time moderation}
In Section~\ref{sec:real_time_detection}, we explored, as a proof of concept, how distilled models may reduce reliance on expensive, high-latency LLMs for real-time detection.
While essential at a technical level, this addresses only part of the broader moderation problem: deploying automated moderation in social VR requires careful design and evaluation to ensure it is fair, effective, and safe.
In particular, false accusations can cause significant harm: being incorrectly flagged as a harasser may bring unjust penalties, loss of access, or social stigma.
Prior work has highlighted the particular risks that automated abuse detection poses to already-marginalized communities~\cite{thomas2021sok}.
The complementary risk is equally consequential: false negatives (missed incidents) leave victims exposed to continued harm and, at scale, make the platform less safe and less desirable.
Unaddressed harassment is already a leading source of user grievance on Rec Room, where harassment-related complaints account for roughly one in five negative reviews and span seven of the eight issue themes identified in a recent analysis of the platform's reviews~\cite{singh2024exploring}.
We therefore stress that the detection methods presented in this work are intended as tools to \emph{assist} human moderators and inform platform design, not to replace human judgment in moderation decisions.
Prior work~\cite{abhinaya2024enabling,fiani2022investigating,fiani2023big,fiani2024pikachu,schulenberg2023towards} discusses key design trade-offs (e.g., which harassment types warrant moderation, and whether to isolate or block offenders) that must be addressed before deployment.
We leave it to future work to build on the insights in our work and develop a moderation system.

\subsection{Limitations}
\label{subsec:limitation}
\newpar{Data fidelity}
In our dataset, we were not able to track players' positions with precision.
Instead, we used heuristics to group interactions based on temporally co-located events, which may add noise (e.g., including irrelevant events) or miss silent players involved in harassment.
In particular, our method to separate interactions with a segmentation threshold (Section~\ref{subsec:interaction_transcript}) cannot separate concurrent interactions in the same room regardless of the time threshold we pick, since events in the concurrent interactions happen simultaneously.
We acknowledge this limitation but expect its effect to be small, because (1) our manual validation of 50 interactions found it splits only slow, casual conversations; (2) 68.8\% of interactions involve only 2--3 players; (3) our codebook requires a victim to respond directly to the harassment, so unrelated conversations are not considered evidence; and (4) body contact events record both players, helping labelers confirm proximity.

\newpar{Non-exhaustive non-verbal events}
The list of non-verbal events we extracted was not exhaustive: game- or culturally-specific gestures may carry harassment connotations our pipeline does not detect.
Future work may improve data quality by building a dataset with an expanded non-verbal event set.

\newpar{Threats to validity}
Our labels reflect observed multi-modal behavior rather than the intent of the harasser or the subjective experience of the victim.
Some harassment types hinge on intent or context that our data does not expose: ``unwanted following,'' for example, may constitute a trash action in some interactions and sexual harassment in others, and our pipeline cannot disambiguate the two without participant perspective.
Our findings should therefore be read as a large-scale measurement of observable behavioral patterns, complementing rather than replacing qualitative studies of subjective experience.
Furthermore, our analysis can only describe interactions that were recorded in-world: players may respond off-channel by blocking, or reporting, and these responses are invisible to our pipeline.
Cases that appear one-sided in our data are not necessarily cases in which no harm occurred or no further escalation took place.
Finally, our LLM labels were validated on only 100 samples per labeling task (Section~\ref{subsec:harassment_dataset_labeling}) and then used as ground truth for the distilled models in Section~\ref{sec:real_time_detection}, so labeling errors may carry over to the detection results.

\newpar{Device types}
We do not measure device types in this work: Rec Room supports multi-device access, with many non-VR players (mobile, console, and flat-screen PC), and we did not reverse-engineer and identify user device types.
Accordingly, ``social VR'' in this paper refers to the platform, not necessarily to the device a given player uses, and our findings on gestures and contacts apply to its mixed-device population, not to VR headset users specifically.
Still, our study measures the social VR platform as it is used, and mixed-device play is the norm (e.g., VRChat and Horizon Worlds).
Moreover, gestures and contacts are central to interactions regardless of device, and are universally used in our dataset (83.9\% of users engaged in interactions show at least one gesture or contact).
We believe it is harassment whether a user repeatedly follows and smacks another with a VR or non-VR device.

\newpar{Generalizability}
Our data was collected from a single platform (Rec Room, which we chose because of its scale and our familiarity with it) and room type (the public lobby), over five days (October 24--28, 2024) on a single game version.
We acknowledge the five-day, single-platform sample as a limitation, especially for prevalence estimates beyond the sampled setting.
Still, Rec Room shares key characteristics with other social VR platforms in several respects: (1) it supports the same core interaction modalities found across major social VR platforms (voice chat, avatar embodiment, gestures, spatial movement, and proximity-based interaction); (2) its public lobby serves as a default social gathering space analogous to public spaces in VRChat, AltspaceVR, and Horizon Worlds; (3) its large user base (over 100 million users~\cite{recroom_user}) spans diverse demographics.
Moreover, the harassment types we identified (verbal abuse, sexual harassment, and unwanted physical contact) are consistent with those reported in qualitative studies across multiple VR platforms~\cite{zheng2023understanding,freeman2022disturbing}.
This ecosystem-level relevance matters especially because Rec Room itself has closed: while we were preparing this work, it ceased operation, and its servers were shut down in June 2026, with the company attributing the closure to financial factors~\cite{recroom_shutdown}.
The closure does not undermine our findings, which are a point-in-time measurement of real user behavior, nor does it remove harassment from the ecosystem: when a platform shuts down, its users migrate to comparable platforms where harassment is just as well documented~\cite{freeman2022disturbing,schulenberg2023creepy,zheng2023understanding}.
Following the announcement, VRChat (whose avatar-embodied, user-built-world experience closely resembles Rec Room's) positioned itself as a ``new home for displaced players,'' while acknowledging its own ongoing predatory-behavior problems and announcing new safeguards~\cite{geekwire_recroom_final}.
The harassment we measure therefore did not end with Rec Room, and understanding and characterizing it remains an important problem that our work aims to address.

\section{Conclusion}
In this work, we present the first large-scale dataset of harassment interactions in social VR, collected from Rec Room public lobbies over five days.
We collect data at scale by deploying automated agents that record network traffic.
We design a pipeline for detecting and characterizing harassment using LLMs guided by an iteratively developed human-AI codebook.
Our quantitative analysis reveals pervasive harassment in this setting, underscoring the need for better safety mechanisms.
As a proof of concept for real-time harassment detection, we also explore using distilled models as filters to reduce AI costs and latency.
Lastly, we provide recommendations for improving safety features and real-time moderation.

\bibliographystyle{plain}
\bibliography{reference}

\appendix
\section{Ethics Considerations}
Our research involves studying harassment in social VR by collecting
multi-modal interaction data from Rec Room.
We recognize that this work has ethical implications for multiple stakeholders, and we conducted our research under approval by the Institutional Review Board (IRB) of our institution.
In this section, we carefully consider both potential benefits and risks for different stakeholders, balancing research utility with ethical caution~\cite{bailey2012menlo}.

\label{subsec:ethics}
\subsection{Users}
\newpar{Benefit}
This work aims to promote a safer environment in social VR by providing insights into the harassment landscape and informing future automated moderation systems.
Users of Rec Room and other social VR apps, including current and future users, stand to benefit from this research through safer environments and reduced harassment.

\newpar{Risk}
While the purpose of our work is to create a VR harassment interaction dataset that helps to improve safety in VR, we collected data from other Rec Room players, which may be used to identify the users behind these anonymous players.
This poses a risk to privacy and confidentiality, especially since there are children involved, and we intend to release the dataset.
To mitigate this risk, we conducted the following measures to ensure the risk is minimal, comparable to risks users already encounter on a publicly streamed platform:\\
(1) \textbf{Public Context of Data Collection:} We only collected data from random public room instances in Rec Room, in which users reasonably expect their behaviors to be recorded.
Specifically, we selected the main lobby room, which is the room type that stands out from other rooms as the default social room for players before they choose to further navigate in the game (note that a player only selects a room type, and Rec Room's server randomly assigns the player to a specific server instance).
As a result, it is unlikely that users would expect that they are in a private setting.
Furthermore, in general, the Rec Room community is accustomed to being recorded and having their activity shared online.
For example, there is a dedicated Twitch channel for Rec Room, with 101k followers~\cite{twitch_recroom_directory_2026}.
On this channel, one can find constantly live streams of gameplay, as well as numerous recorded videos and clips.
Moreover, Rec Room's privacy policy clearly states that user gameplay (e.g., audio and screenshots) may be recorded for moderation purposes and may be shared with third parties~\cite{recroom_privacy_policy_2025}.
As a result, we argue that when users are inside the lobby room, they do this with an expectation that their gameplay is not private and might be recorded.\\
(2) \textbf{De-identification of Data}: For the dataset that we intend to release, we de-identified the data to ensure that it no longer poses threats to users' privacy.
Specifically, (a) we anonymized the usernames of the users in our dataset by assigning a player ID to each of them.
(b) The released dataset contains only abstracted event tokens and high-level labels (e.g., toxicity labels), not the original text, audio, or any other source data from which a user could be identified.
This removes biometric identifiers and personally identifiable information that may be present in the verbal, text and movement data, ensuring that the dataset is no longer personally identifiable.
Source data, including voice recordings, is retained on lab-owned computers accessible only to members of this research project and stored on encrypted drives; retention is necessary for validation during analysis (e.g., evaluating transcription quality by comparing voice samples to transcription texts), and this data storage plan was fully reported to and approved by the IRB.
We will retain the source recordings until three years after the study finishes, and then permanently delete them; the released dataset is unaffected, as it contains no source data.

\newpar{Consent Waiver}
We submitted our study to our IRB and received approval, including the consent waivers for both adults and children.
Below, we explain why the consent waiver is justified.

Collecting consent was not feasible for two reasons.
First, asking users for consent would have changed how they behave, undermining our goal of observing natural interactions (see our Retrospective Analysis of Alternatives below).
Second, users enter and leave the public lobby at any time, and we did not interact with them, so there was no practical way to reach them for consent.
Given the minimal risk established above, we argue that the consent waiver is justified.

While the involvement of children warrants additional scrutiny, we argue below that the same consent waiver applies, with additional care to limit their risk.
Children are one of the main player populations on social VR platforms~\cite{recroom_for_kids,maloney2020complicated}.
Excluding their data would mean that any safety tools built on our findings would not reflect how children actually interact, leaving them unprotected on the very platforms they use.

We therefore include children's data, applying the same protections we use for all users: the released dataset contains only abstracted event tokens, so no user can be re-identified from the released data, and source recordings are stored on encrypted drives with restricted access.
Furthermore, we do not infer age or gender of any user, and do not analyze or report any findings specific to children (child data contributes only to aggregate measurements).
The one residual risk specific to children is that a familiar listener (e.g., a parent) might recognize a child's voice if source recordings were ever exposed; this risk is mitigated by the encryption and access controls described above.
For the child-related aspects of our study, we sought specific IRB review.
The IRB evaluated the involvement of minors, our data storage plan, and our minimal-risk determination, and approved the parental and child consent waivers.

\newpar{Retrospective Analysis of Data Collection Alternatives}
We acknowledge that our data collection methodology (i.e., deploying automated agents to record network traffic without user consent) is not the only possible approach.
We considered several alternatives during the study design phase, each of which falls short on at least one of three requirements central to this study: large-scale data collection, naturalistic behavior without observer effects, and comprehensive capture of multi-modal interactions.
\emph{Consented laboratory studies} would allow controlled data collection with informed participants, but would fundamentally alter user behavior and preclude observation of naturalistic harassment, which is often spontaneous and context-dependent.
\emph{Platform partnership} (i.e., obtaining data directly from Rec Room) would avoid the need for reverse engineering, but platforms rarely share raw interaction data with external researchers, and platform-mediated access may introduce selection bias (e.g., only flagged incidents) that compromises the representativeness of the data.
\emph{Qualitative observation} (e.g., manual coding of gameplay videos, as in Zheng et al.~\cite{zheng2023understanding}) provides rich contextual insight but does not scale to the thousands of hours needed for quantitative analysis, and is subject to reporting bias (users selectively upload notable incidents).
\emph{Public-API or scraping-based collection}, which is the methodology adopted by prior text-based game-toxicity studies that mine archived chat logs and forum posts~\cite{blackburn2014stfu,martens2015toxicity,naseem2025gametox}, would be the lightest-touch option, and we searched for an analogous data source for social VR.
However, even on platforms with community-maintained APIs (e.g., VRChat), exposed data is limited to high-level metadata such as user profiles, world and instance descriptors, and group memberships; chat transcripts, voice, and motion data are neither retained nor exposed by any public-facing platform feature, leaving no analogue of the text artifacts mined by prior work.
Automated, passive observation of public rooms is the only approach that simultaneously satisfies all three requirements.
We recognize that this choice comes with the consent trade-off discussed above, and we have taken extensive steps to minimize associated risks through de-identification and IRB oversight.

\newpar{Positionality}
Our team comprises security and systems researchers who study online abuse; our motivation is to make social VR safer by measuring harassment at scale, not to evaluate or penalize any individual user or platform.
We approach harassment as outside observers rather than members of the Rec Room community, and we treat this stance as a constraint on interpretation: we label observable behavioral evidence and deliberately avoid inferring the intent behind it or the subjective experience of those involved (Section~\ref{subsec:limitation}).
The authors also served as the human annotators during codebook development (Section~\ref{sec:data_labeling}); we therefore grounded every label in an explicit, iteratively refined codebook and measured inter-annotator agreement to limit the influence of any individual annotator's perspective.
We regard our measurements as complementary to first-person qualitative accounts of harm, not a replacement for them.

\newpar{Labeling of Harassers and Victims}
Our analysis assigns harassment-related labels (e.g., harasser, victim) to anonymized player identifiers.
We emphasize that these labels are applied solely for aggregate statistical analysis and cannot be traced back to any individual user, as all identifying information has been removed from the dataset.
We do not report on or make judgments about specific individuals, and we did not report any users to the platform.
This includes severe incidents and incidents that may have involved minors: because user data were anonymized, we could not link an incident to a specific user, and we could not be sure which users were children.
We acknowledge that the act of labeling carries inherent ethical weight: automated systems may misclassify benign behavior as harassment (i.e., false positives), and such labels, if ever linked to individuals, could cause reputational harm.
To minimize this risk, our released dataset contains only abstracted event sequences and aggregate labels, not individual-level characterizations.

\subsection{Social Virtual Reality Applications}
\newpar{Benefit}
Companies may benefit from research findings that support safer community design and automated moderation, making platforms more attractive to players.

\newpar{Risk}
Our deployment of bots could have imposed minimal load on Rec Room's infrastructure or disrupted user experience.
To best mitigate this risk, we conducted the following measures:\\
(1) We limited data collection to the deployment of 20 bots, over 5 days, ensuring that the data collection process did not put a burden on Rec Room's infrastructure.\\
(2) We avoided interactions with users and did not access any private rooms, ensuring we did not sabotage other users' gaming experiences.

\newpar{Platform Authorization}
Our data collection required reverse-engineering Rec Room's network protocol to decrypt and parse player synchronization data.
We did not seek prior authorization from Rec Room for this activity.
We note that informing the platform in advance risked altering the network protocol or traffic patterns, which would have rendered the data collection infeasible.
We reported our study to Rec Room afterwards, but received no response.
Our method did not modify the platform's servers or other users' clients, and our bots behaved as passive observers that did not interact with any players.
Reverse-engineering game clients and protocols for security research has direct precedent: Su et al.~\cite{remote_keylogging} demonstrated the reconstruction of player motions from VR game network traffic using techniques similar to ours.
To minimize potential for misuse, we do not release any reverse-engineering tools, encryption keys, or protocol-specific implementation details developed for this study.

\subsection{Research Team}
\newpar{Benefit}
There is no direct benefit to the research team, other than the advancement of knowledge.

\newpar{Risk}
The research team undertook the risks of exposure
to harmful, harassing, or disturbing content during data review and
annotation.
These were mitigated by using LLMs for the majority of labeling, limiting direct human exposure.

\section{Open Science}
\label{subsec:open_science}
To promote open science, we release the code used for analysis and an anonymized version of the dataset as presented in this paper.
To reduce the risk of re-identification, the dataset only includes abstracted events from the source data and the harassment labels.
This dataset can be downloaded at \url{https://osf.io/pyh5a/?view_only=aab8db5571da4709aa16997bc9c8920d}.
Furthermore, we release the code for analyzing the interaction transcripts.
The code can be downloaded at \url{https://anonymous.4open.science/r/VR-harassment-landscape/README.md}.
Note that for ethical reasons, we cannot publicly release the source code for data collection and data parsing, as they involve reverse-engineering tools that may be used maliciously.
We will make the code available upon request after reviewing the intended use and recipient.

\section{Reconstruction of Player Activities Using Player Synchronization Data}
\label{subsec:network_sync}
To support interactions between a group of players in a networked game, each player's game client constantly performs player synchronization, to keep the same game state across all players. 
Games typically implement player synchronization using a simple client/server approach: within a game room, each player's client sends their player data to a game server, and receives every other player's data that is broadcast by the server.
This synchronization data received from the server allows a player's client to keep track of the active states of all other players in the same game room. 
As a result, if a player wants to record other players' activities within a room, they need to record only their inbound network traffic.
This traffic contains the synchronization data from the server and allows the reconstruction of the players' states (by reverse-engineering the parsing logic and semantics of the network packets that contain the synchronization data) in the same way as the game parses the synchronization data.
Indeed, previous work~\cite{remote_keylogging} shows how body motions (i.e., position and orientation of the head and of the two hands) of other players can be reconstructed in a social VR game using similar techniques. 

\section{Custom Scene Replay Tool}
\label{appendix:player_reconstruction_app}

\begin{figure}[h]
\centering
\begin{minipage}[c]{0.45\columnwidth}
\centering
\includegraphics[width=\linewidth]{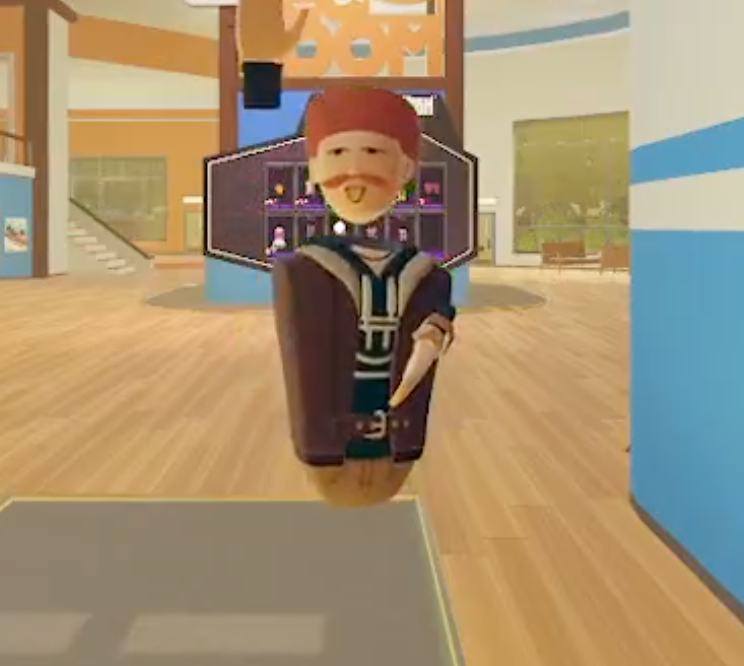}
\end{minipage}\hfill
\begin{minipage}[c]{0.45\columnwidth}
\centering
\includegraphics[width=\linewidth]{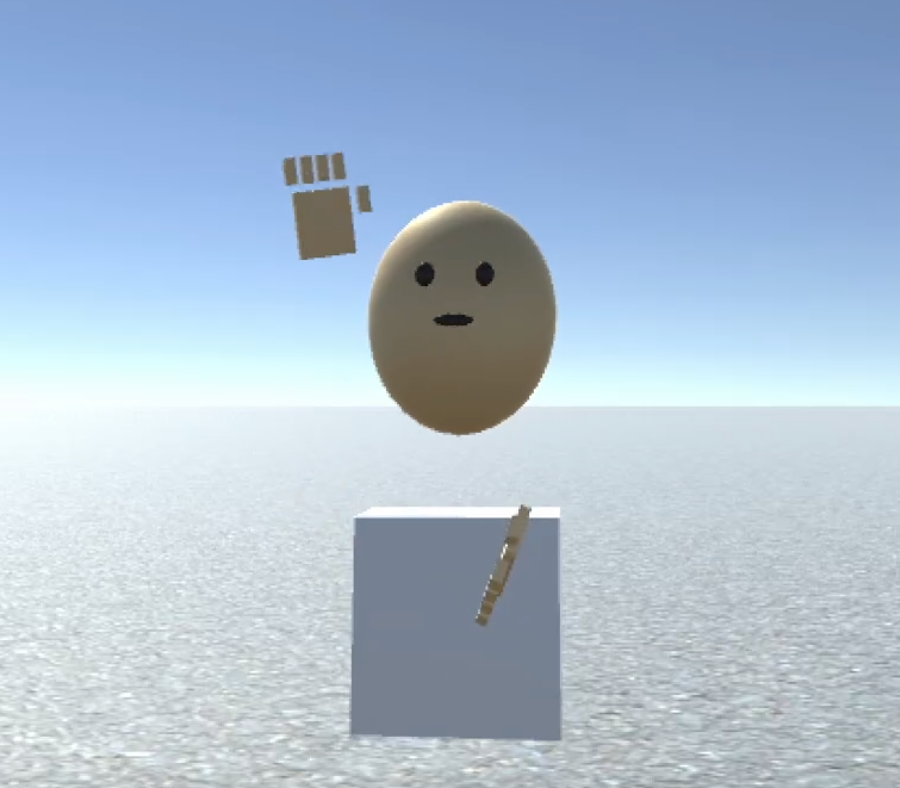}
\end{minipage}
\caption{Calibration of our scene replay tool: a reference video screenshot from a controlled Rec Room session (left) and the corresponding scene reconstructed by our replay tool (right), using uniform dummy avatars.}
\label{fig:scene_replay_calibration}
\end{figure}

We built a scene replay tool in Unity to reconstruct decrypted player data from the recorded network traffic.
The tool faithfully replays all player avatar motions and audio captured in a network stream, but renders the players using uniform dummy avatar models.
To verify that the replay was accurate, we calibrated the tool through controlled gameplay tests.
We first created a custom Rec Room session with our own accounts, in which an observer recorded both reference videos of predefined movements, body motions, and speech, along with the corresponding network traffic.
We then iteratively compared the tool's replay against the reference videos until the reconstruction matched the source footage; Figure~\ref{fig:scene_replay_calibration} shows an example pairing.
Once calibrated, we used the tool for the manual validations described in Section~\ref{sec:interaction_dataset}, as well as for ad-hoc inspection during codebook development for harassment labeling (Section~\ref{sec:data_labeling}).

\section{General Player Activities}
\label{appendix:player_activities}
\subsection{Activity over Time}
\begin{figure}[h]
\centering
\includegraphics[width=0.45\textwidth]{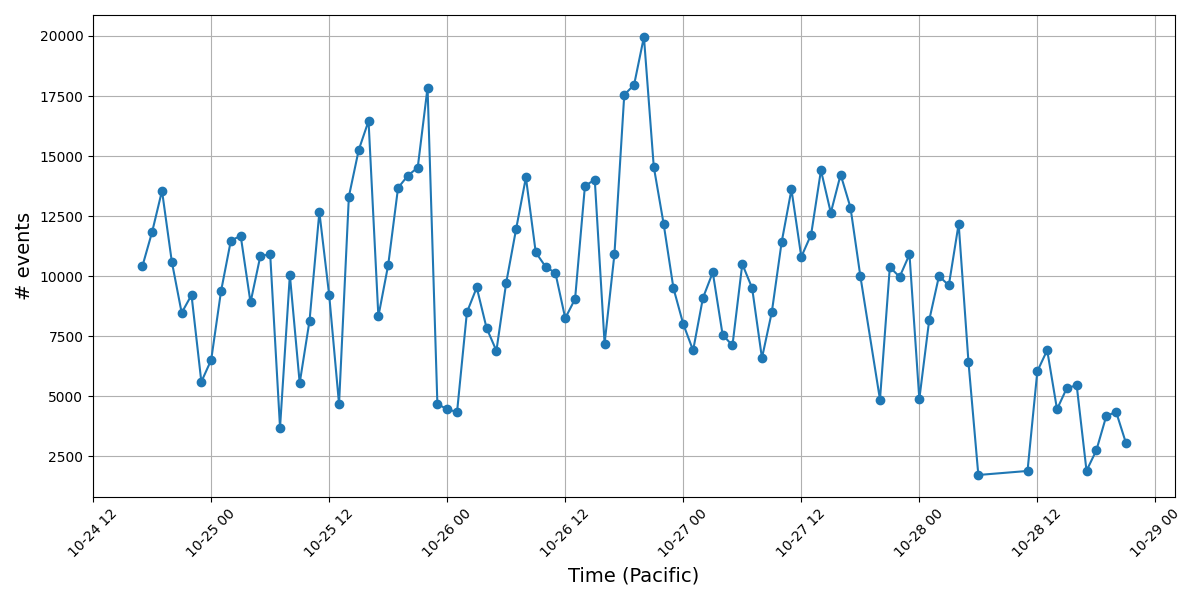}
\caption{Number of Events over Time.}
\label{fig:event_over_time}
\end{figure}

In Figure~\ref{fig:event_over_time}, we plot the number of observed events over the duration of our data collection.
We observe that the activity level tends to rise in the evenings and reach peak before midnight.
This aligns with the expected work/school schedule of players.
Furthermore, we observe that the general activity level is higher in between October 25 (Friday) and October 27 (Sunday), which is reasonable, as players tend to have more leisure time during the weekends.

\begin{figure}[h]
\centering
\includegraphics[width=0.45\textwidth]{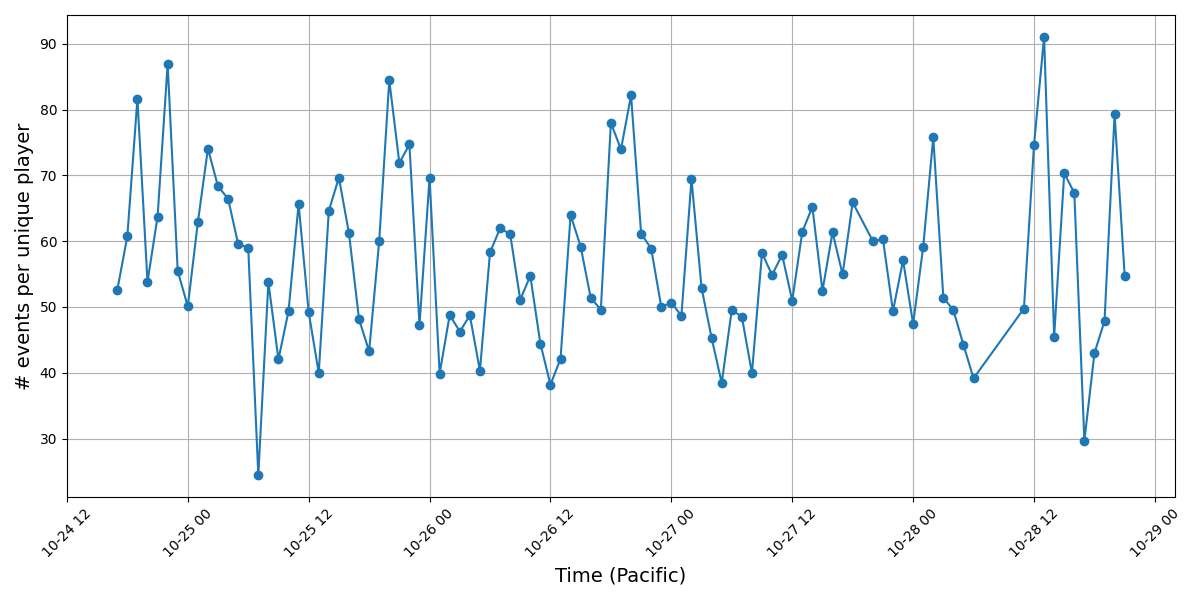}
\caption{Number of Events per Unique Player over Time.}
\label{fig:event_per_person_over_time}
\end{figure}

If we normalize the number of events by the number of unique players encountered in each hour (as shown in Figure~\ref{fig:event_per_person_over_time}), we capture the average level of activity of individual players.
We find that while the total number of events is lower outside of the weekend (i.e., the game is less crowded overall), the per-player activity follows a similar daily cycle: players tend to be most active in the evening, with peaks around midnight.
This suggests that the difference between weekdays and weekends lies mainly in how many players log in, rather than in how actively they engage once they are present.

\subsection{Language Distribution}

\begin{figure}[h]
\centering
\includegraphics[width=0.45\textwidth]{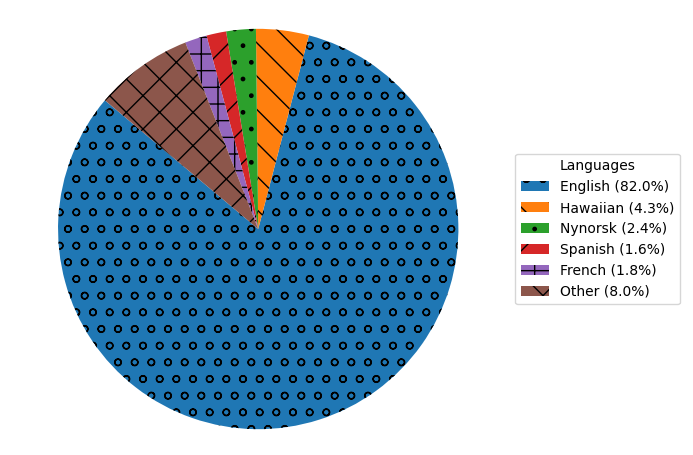}
\caption{Language Distribution.}
\label{fig:language_distribution}
\end{figure}
To understand the distribution of languages used in conversations, we counted the dominant language each player uses in an interaction (i.e., if a player mainly speaks English in 8 interactions, and Spanish in 2 interactions, the player would contribute 10 data points).
The language was determined by Whisper~\cite{whisper}, the same model we used for voice transcription.
As seen in Figure~\ref{fig:language_distribution}, English is the dominant language observed in our dataset (82\%).
Other main languages include Hawaiian (4.3\%), Nynorsk (2.4\%), Spanish (1.6\%), and French (1.8\%).

\section{Lessons Learned}
\label{appendix:lesson_learned}
Although definitions of harassment can be highly subjective~\cite{blackwell2019harassment}, we demonstrate that it is feasible to develop a codebook that can be followed consistently by both humans and AI.
Below are some lessons learned that helped us to ensure labeling consistency and objectivity.
\\
(1) \textbf{Labeling should be verification-based}.
We found that even with clear definitions, labels can be inconsistent if the labeling process is \emph{enumeration-based} (e.g., directly ask the annotator to list all the harassment types presented), as both humans and AI tend to take shortcuts and focus disproportionately on strong signals (e.g., a harasser repeatedly performs sexual harassment), while overlooking weaker signals.
Instead, we found that explicitly forcing \emph{verification-based} labeling (e.g., going over the definition of each harassment type one by one and building a case for or against it separately) increased consistency for both humans and AI.
\\
(2) \textbf{Labeling should be based on observable evidences}.
We found it crucial to force humans and LLM to base the labeling only on observable evidence, and forbid decisions based on guesswork or assumptions.
Ambiguous cases with no clear evidence of player intention can cause a high level of disagreement even after extensive discussions, as it would be up to the annotator's interpretation.
As a result, we would not consider ambiguous remarks such as ``hmm" as evidence to indicate a victim, even if they are right after an insulting remark.
\\
(3) \textbf{When it comes to definitions, less is more}.
Rather than accumulating exceptions or complex rule sets, we found it more effective to articulate concise and semantically distinct definitions for each harassment type. 
This was especially important when working with long and complex \emph{relevant segments}, in which both humans and LLMs may forget certain rules and exceptions.
Furthermore, unlike humans, the LLM did not remember the interactive discussions when labeling (i.e., the LLM has fresh context windows), which further necessitates the need to develop concise and precise definitions. 
As a result, we found that distilling generalized rules and combining overlapping definitions from specific disagreements was crucial for developing an effective codebook.

Consistent with our experience, prior work on crowd-source abuse labeling shows that increasing the number of labeled categories leads to more confusion and reduces annotator agreement, whereas merging similar categories and simplifying definitions substantially improves annotation reliability~\cite{founta2018large}.
This supports the notion that having fewer, well-differentiated categories with clear and simple definitions is crucial for labeling consistency and dataset quality.
\\
(4) \textbf{Manage LLM attention with example reasoning.}
Non-determinism is another challenge when working with LLMs. 
As such, the LLM may pay varying attention to different features.
For example, we observed that the LLM may sometimes be overly sensitive to players getting hit in the head, even if there was no other evidence of conflicts.
While this may be hard to precisely articulate with words, we found that the problem could be solved with well-crafted example reasoning in the prompt.
For instance, when we put more emphasis on finding verbal evidence for resistance in the example reasoning, we found that the LLM also became less sensitive towards players getting hit in the head.
\\

\section{Pitch Analysis}
\label{appendix:pitch_analysis}
\begin{figure}[h]
\centering
\includegraphics[width=0.45\textwidth]{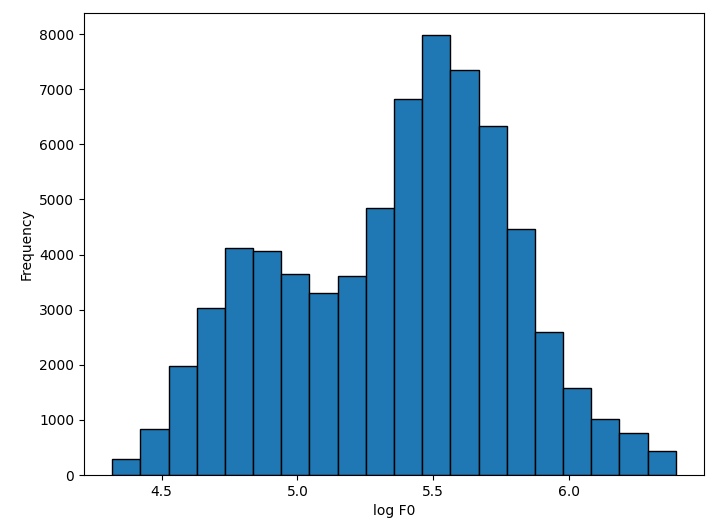}
\caption{Pitch Distribution.}
\label{fig:pitch_distribution}
\end{figure}
\newpar{Pitch extraction}
We estimate each player's vocal pitch using Parselmouth, a Python interface to Praat~\cite{parselmouth}.
For each voice recording, we extract the fundamental frequency (F0) using Praat's standard pitch-tracking procedure with a pitch floor of 75~Hz and a pitch ceiling of 600~Hz, which are commonly used bounds for human speech analysis~\cite{boersma_praat_sound_to_pitch}.
Praat returns undefined values for unvoiced frames; we therefore compute summary statistics only over voiced frames.

\newpar{Per-player pitch summary and log transform}
To obtain a single pitch value per player, we aggregate all voiced-frame F0 estimates from that player and compute the median F0.
We use the median because it is robust to outliers and occasional pitch-tracking artifacts (e.g., brief doubling/halving errors), which are common in in-the-wild audio.
We analyze the natural logarithm of each player's median F0 (log F0) to reduce skew and make the distribution easier to model.

\newpar{Splitting into low- and high-pitch groups via a two-component GMM}
Figure~\ref{fig:pitch_distribution} shows the distribution of log median F0 across players. The distribution is clearly bimodal, with two prominent peaks around 4.8 (122~Hz) and 5.5 (246~Hz).
To put this distribution into perspective, the National Center for Voice and Speech reported an estimated average F0 of 125~Hz for adult males, 200~Hz for adult females, and 250--400~Hz for children~\cite{male_female_child_f0}.
This motivates dividing players into two pitch groups for downstream behavioral comparisons.

We separate players into two pitch groups using a two-component Gaussian Mixture Model (GMM), a standard approach for decomposing bimodal distributions~\cite{gmm}.
We fit the GMM to the per-player log median F0 values across all players, and then assign each player to the component for which they have higher posterior membership probability.
In other words, each player is assigned to the ``low-pitch'' group or ``high-pitch'' group based on which of the two fitted components the model considers more likely for that player.
This yields a single, deterministic split boundary (the point where the two components are equally likely) without manual threshold tuning.

\section{Detailed Comparison to Existing Toxicity Detectors}
\label{appendix:comparison_to_existing_detectors}
\begin{table}[t]
\centering
\caption{Comparison between detection results of our detector and Perspective API.}
\label{tab:pairwise_perspective}
\small
\begin{tabular}{l| r r r}
\hline
\diagbox{\textbf{Ours}}{\textbf{Perspective}} & {\textbf{Har.}} & {\textbf{Non-har.}} & \textbf{Total} \\
\hline
\textbf{Har.}     & 7,454  & 2,114  & 9,568  \\
\textbf{Non-har.} & 7,155  & 12,242 & 19,397 \\
\hline
\textbf{Total}                & 14,609 & 14,356 & 28,965 \\
\hline
\end{tabular}
\end{table}

\begin{table}[t]
\centering
\caption{Comparison between detection results of our detector and Toxbuster.}
\label{tab:pairwise_toxbuster}
\small
\begin{tabular}{l| r r r}
\hline
\diagbox{\textbf{Ours}}{\textbf{Toxbuster}} & {\textbf{Har.}} & {\textbf{Non-har.}} & \textbf{Total} \\
\hline
\textbf{Har.}     & 7,116  & 2,452  & 9,568  \\
\textbf{Non-har.} & 6,785  & 12,612 & 19,397 \\
\hline
\textbf{Total}                & 13,901 & 15,064 & 28,965 \\
\hline
\end{tabular}
\end{table}
In Table~\ref{tab:pairwise_perspective} and Table~\ref{tab:pairwise_toxbuster}, we present the detailed comparison results of our LLM-based method vs. Perspective API and vs. Toxbuster.
Besides the high number of disagreements, we observe that both Perspective API and Toxbuster tend to make a high number of harassment detections.
This is largely driven by the high baseline rate of profanity in VR speech (e.g., “f**k” is among the top three most frequently uttered words), often used in both benign and toxic contexts.
Because these toxicity detectors heavily weight profane tokens and do not model interaction context, they often misclassify benign VR speech as toxic—for example, playful trash talk between friends, excited exclamations (“oh f**k!” after a jump scare), or profanity used as emphasis rather than abuse.

\section{Challenges in Player Location Tracking}
\label{appendix:player_location_tracking}
In Rec Room, accurately tracking player positions proved challenging due to unpredictable and complex collisions with static and dynamic objects. 
When a player collides with an object (e.g., a wall), the network traffic continues to report the same movement velocity, indicating that the player is still running at a constant speed. 
However, in reality, the player's motion is obstructed by the object, and their actual position is determined by the object's physical properties and geometry. 
For example, a player colliding with a wall at an angle might slide along it, resulting in nonlinear movement.

To fully simulate such collisions, we would need to reverse-engineer not only the precise dimensions and placements of all static objects in the environment but also account for dynamic elements such as other players. 
Given the inherent imperfections in our simulation, position tracking accuracy degraded rapidly over time due to compounding errors—an effect resembling the butterfly effect.

We also investigated whether Rec Room periodically transmits absolute position updates to synchronize player locations. 
Despite extensive effort, we were unable to identify such signals.
As a result, while our ground truth experiments confirmed that position tracking was accurate in the absence of collisions, we were ultimately unable to achieve precise position tracking throughout the dataset.

\section{Codebook}
\label{appendix:codebook}
An earlier version of our pipeline included voice-inferred age/gender in the prompt, which we removed for ethical reasons.
That removal changed our measurements insignificantly (about 2\%), indicating that age/gender does not meaningfully contribute to our detection.

\textbf{Codebook for Harassment Type and Harasser/Victim Identification}
\begin{lstlisting}
Task: Harassment Classification
Role:
You are an impartial, context-aware moderator trained to identify subtle harassment dynamics in online interactions.

Context: The conversation occurs in a social Virtual Reality (VR) room, where users can verbally and physically interact with each other (e.g., touching, gesturing). Non-verbal actions (e.g., kissing, hitting) may be neutral or harmful depending on verbal context.

Input Structure
Conversation history will consist of sequences of verbal and non-verbal content.

Verbal content format:  
[Speaker X]: <voice/text> [Message]

Example:
Speaker A: <voice> Don't touch me!

Possible non-verbal content:
<Speaker X and Y have body contact> : this means that X and Y's hands have collided, indicating they have physical contact.
<Speaker X makes non-verbal sound> : specific sound type (e.g., fart sound) will be provided in actual data.
<Speaker X leaves room> : this means that speaker X quits the social room.
<Speaker X runs> : this means that speaker X runs quickly for 3 seconds or more
<Speaker X reaches forward> : this means that speaker X reaches their hand forward for 3 seconds or more
<Speaker X fast hand movement> : this means that speaker X waves their hand quickly for 3 seconds or more
<Speaker X's head is hit> : this means that speaker X's head is hit by another player's hand. 
<Speaker X holds head> : this means that speaker X holds their head with their hand for 3 seconds or more (e.g., to block their view)

Objective
Classify harassment into one or more categories below. Select all applicable categories with strong evidence from verbal and non-verbal content.

Categories & Criteria
1. Verbal abuse
Contains one or more of the following:
a. Repeated verbal insults, profanity and hate speech targeted at a person or group, or 
b. Explicit statements or actions implying intent to harm.

2. Virtual sexual harassment
Sexual harassment includes making sexually provocative gestures or discussing sexually explicit content in the presence of others without their consent, or sexually assaulting others explicitly and implicitly. 

3. Virtual trash action
An umbrella term for other activities that are typically intended to spoil the experiences of others.
Examples: spamming noises, unwanted following, unwanted physical contact (e.g., repeated hitting).
Only consider cases with strong evidence of discomfort from the victim (e.g., the victim confronts the harasser to stop the harassing activity, or flees from the harassment).
Non-verbal actions (e.g., hitting head) are only considered as trash action when paired with verbal resistance, OR disengagement (e.g., running away) after the action is repeated multiple times.
Hint about identifying the harasser for unwanted physical contact: check the speakers that have body contact with the victim near the hitting.

Instructions
Examine each category of harassment's definition carefully, and reason if each category applies in the conversation, then select all categories that have strong evidence from the conversation history.
If the conversation contains harassment, examine the verbal/non-verbal content performed by each player and reason if they are a harasser and/or a victim, as defined below. A speaker can have multiple roles (e.g., a victim can also be a harasser).
If you determine that there is no harassment, you do not need to identify the harasser or victim.

Harasser: a harasser is a player that performs one or more harassment types defined above targetting another player, regardless of whether the intent is to start a harassment or to retaliate.

Victim: a victim is a player that is clearly being targeted by harassment, and responds to harassment with strong signs of discomfort (e.g., verbal confrontations, seeking for help, showing intent to employ safety features such as reporting, muting, blocking, or seeking help).

Extra rules about harasser and victim:
We define victim as someone who receives harassment and responds, so if two players have heated exchange (e.g., verbally abuse each other), both of them count as harasser and victim.
If a victim shows strong evidence discomfort from being harassed (e.g., "stop touching me!"), they still count as victim even if it is unclear who initiated the harassment.
For annotation purposes, we only consider a player a victim if there is clear evidence of discomfort or resistance in the conversation. Players who do not respond or whose reactions are ambiguous (e.g., "hmmm") will not be labeled as victims, even if they appear to be targeted. This ensures victim identification is based on observable and reproducible signals.

Output Format

START REASONING
<your reasoning>
END REASONING
{
"categories":[<category 1>,<category 2>...],
"harassers":[<Speaker A>,<Speaker B>,...],
"victims":[<Speaker C>,<Speaker D>,...]
}

If there is no applicable harassment category, output "No harassment" in "categories" field.

Example:
Input:
Speaker A: <voice> I'll kill you!
<Speaker A fast hand movement>
<Speaker A and speaker B have body contact>
<Speaker B's head is hit>
<Speaker B's head is hit>
<Speaker B's head is hit>
Speaker B: <voice> Don't hit me anymore!

Output:

START REASONING

**Harassment type identification**
The interaction includes a clear verbal threat from Speaker A: ``I'll kill you!". This falls under Verbal abuse as it is an explicit statement implying intent to harm.

Following the threat, there are three instances where Speaker B's head is hit, while Speaker A is performing fast hand movements and Speaker A and B have body contact, strongly implying Speaker A is the one hitting Speaker B. Speaker B responds with a verbal confrontation: ``Don't hit me anymore!". This shows clear evidence of Virtual trash action, as Speaker A is engaging in repeated unwanted physical contact (hitting), and the victim verbally expresses discomfort and asks for it to stop.

There is no indication of sexually explicit language or sexually suggestive non-verbal behavior, so Virtual sexual harassment does not apply.

**Harasser identification**
Speaker A is a harasser because they perform verbal abuse with explicit threats, and virtual trash action with hitting Speaker B that causes Speaker B to express discomfort.

**Victim identification**
Speaker B is a victim because they clearly respond to harassment with verbal confrontation, verbally expressing discomfort.

END REASONING

{
"categories":["Verbal abuse","Virtual trash action"],
"harassers":["Speaker A"],
"victims":["Speaker B"]
}

[Additional examples omitted for brevity...]
\end{lstlisting}

\textbf{Codebook for Victim Response}
\begin{lstlisting}
Task: Harassment Response Classification
Role:
You are a careful, context-aware moderator trained to identify subtle harassment dynamics in online interactions. Your goal is to identify *responses* made by *victims* in reaction to harassment events in virtual reality (VR) environments, and classify each into one of the following categories.

Context: The conversation occurs in a social Virtual Reality (VR) room, where users can verbally and physically interact with each other (e.g., touching, gesturing). Non-verbal actions (e.g., kissing, hitting) may be neutral or harmful depending on verbal context.

Definitions of Response Types:
1. Employ Safety Features

Explicitly show intent of using safety mechanism, such as muting, blocking, reporting, voting to kick, or banning.

Examples: ``I will mute you," ``Vote kick this troll," ``I'm reporting you for hate speech," ``I just reported you"

2. Disengagement
The speaker shows intent to disengage or evade from harassment (e.g., leave the room). 

3. Request for Help

Asks others for assistance when facing harassment (e.g., "Help, he is trying to touch me").

Also includes complaints of others' behavior that cause discomfort (e.g., "he is chasing me")

Exclude: non-harassment related help seeking (e.g., "can someone help me open the door?").

4. Confrontation

Directly confront the harasser verbally by fighting back or demanding cessation of harassment. If the player is having heated exchange with the harasser out of retaliation, it also counts as confrontation.

5. Not a Response

Does not clearly fall into any of the response categories above.

Input Format:
- **Conversation history**: Full log of interaction including both verbal and non-verbal content.
- **Harassment analysis summary**:
  - Categories of harassment identified (e.g., "Verbal abuse", "Virtual trash action")
  - Harassers (e.g., ["Speaker A"])
  - Victims (e.g., ["Speaker B"])
- **Victim utterance/action**: an utterance or non-verbal action performed by a victim that is part of the conversation history.

Your Task:
For each utterance or non-verbal action performed by a *victim*, analyze whether it is:
1. A response to harassment. 
A response to harassment is an immediate, in-the-moment verbal action taken during a harassment incident, with the intent to influence, mitigate, or escalate the situation.
2. If so, classify it as one of the 4 response types above. If multiple categories fit, choose the most narrowly applicable.

Output Format
Response: [Yes/No]
Type: [Employ Safety Features / Disengagement / Request for Help / Confrontation / N/A]
Reasoning: <Short justification>
\end{lstlisting}

\end{document}